\documentclass[aip,pof,preprint,amsmath,amssymb,floatfix]{revtex4-2}
\usepackage{graphicx,booktabs}
\usepackage[unicode,hidelinks]{hyperref}
\newcommand{\bv}{\boldsymbol V}
\newcommand{\bu}{\boldsymbol u}
\newcommand{\bmom}{\boldsymbol m}
\newcommand{\bk}{\boldsymbol k}
\newcommand{\bx}{\boldsymbol x}
\newcommand{\bt}{\boldsymbol\tau}
\newcommand{\ii}{{\rm i}}
\newcommand{\dd}{{\rm d}}
\newcommand{\norm}[1]{\left\|#1\right\|}
\hypersetup{pdftitle={Spectral optimization of variational reconstruction weights for viscous vortex transport on triangular meshes},pdfauthor={Chong-Bo Zhou}}
\begin{document}
\title{Spectral optimization of variational reconstruction weights\texorpdfstring{\\}{ }for viscous vortex transport on triangular meshes}
\thanks{An earlier version of this article was submitted to \emph{Physics of Fluids}. If published there, the article will be available at \url{https://pubs.aip.org/aip/pof}.}
\author{Chong-Bo Zhou}\email{zcb20@tsinghua.org.cn}\affiliation{Independent researcher}
\begin{abstract}
Derivative penalties in cubic variational reconstruction influence both the attenuation and the phase of a viscous vortex. We derive a finite-time objective from the transverse spectrum of a compact vortex by averaging the linearized error over its release position. Joint optimization on eight periodic triangulations gives a single positive weight vector for all faces. A computer-assisted proof bounds the objective gap to a strict constrained local minimum by $10^{-15}$. We then restore the cross terms between incident waves to test the effect of averaging. At the specified resolution and physical parameters, we consider all 16 periodic diagonal patterns on each of two vertex sets. For every release position of the complete vortex, the linearized momentum error decreases by more than 27.5\% and 30.5\% relative to spectral and Taylor weights, respectively. A separate bound covers arbitrary coherent superpositions on complete shells containing 116 signed wave vectors. Across 114 nonlinear compact-vortex comparisons on displaced and scattered meshes, the median momentum error reductions are 48.22\% and 54.56\%. For the Taylor--Green vortex they are 37.71\% and 46.23\%. Application to wall-vorticity reconstruction on a NACA 0012 airfoil at chord Reynolds number 1000 illustrates how coupling to the steady flow and the first grid spacing affect the gain.
\end{abstract}
\maketitle

\section{Introduction}
A compact vortex convected through a periodic domain provides a direct test of numerical dissipation.\cite{yee,ricchiuto} At a fixed observation time, however, a vortex of the correct strength can still give a large momentum error if its core has moved too far. Physical diffusion adds a further constraint. A discretization that retains more kinetic energy may underestimate the viscous decay. A useful choice of reconstruction weights must therefore account for both the strength and the position of the disturbance.

High-order compact finite volume schemes couple neighboring polynomials to recover derivatives from cell averages.\cite{cls1,cls2} This coupling can be implemented by a sequence of explicit reconstructions\cite{cls4} or retained in an implicit polynomial solve.\cite{setz} For acoustic propagation, both moving least squares and compact gas-kinetic formulations have been used on irregular grids.\cite{nog,gks} Recent developments also address incompressible flow and artificial viscosity near shocks.\cite{wen,wu} In smooth viscous flow a distinct question remains even when the stencil, flux, and polynomial space are fixed. How much continuity should be imposed on each derivative at a face?

Variational reconstruction determines the polynomial in each cell by penalizing jumps in the solution and its derivatives.\cite{vr} Taylor scaling and spectral analysis have supplied practical choices for these penalties.\cite{pan,huang} Zhou, Wang, and Ren used errors in the advection of sinusoidal data to train a mapping from local geometry to derivative weights.\cite{zhou} Subsequent work considered highly stretched grids in turbulent flows.\cite{aspect} Here we ask how far a single vector, computed before the flow calculation, can accommodate changes in both the vortex and the mesh. Such a vector requires no geometric decision at a face and can be inserted directly into an existing reconstruction matrix.

A second line of work optimizes dispersion and dissipation. Compact differences and dispersion-relation-preserving schemes control the modified wavenumber,\cite{lele,tam} and finite volume formulations extend this idea to cell averages.\cite{gai,pop} On triangular grids, wave direction and the number of discrete branches both enter the response.\cite{he} Projecting only onto a single eigenvalue can then discard part of the error carried by the initial data. We instead propagate the cell averages of each incident wave and measure the error in all four linearized flow variables.

The difficulty is that reversing a diagonal changes the propagation of discrete waves even at fixed point density.\cite{azevedo,danilov,resolution} Optimized wave schemes often weight errors over a prescribed frequency band.\cite{gcfd,cpr} For a vortex, its velocity spectrum supplies a physical measure on that band. We combine this measure with the response of the full linearized gas equations on several triangulations. This retains the coupling between the incident shear wave and other discrete modes. The resulting error can be separated into components that explain why the same coefficients give different gains on different meshes.

Two choices in this construction call for a separate test. A translation average can conceal destructive or constructive interference at an individual release position. Parallel and checkerboard diagonals also sample only part of the possible connectivity at fixed vertices. We therefore freeze the coefficients before restoring the relative phases of the waves and exhausting all diagonal assignments of the periodic patch. This separates the question of how to choose the coefficients from that of which incident fields share the improvement.

Section~\ref{sec:method} specifies the finite volume scheme. Section~\ref{sec:opt} derives the weights and their bounds. Section~\ref{sec:tests} first isolates spatial reconstruction, then examines viscous vortices with and without mean translation. The subsequent tests vary the disturbance and transfer the coefficients to an airfoil wall closure. Section~\ref{sec:end} summarizes the findings.

\section{Finite volume formulation}\label{sec:method}
\subsection{Governing equations and numerical fluxes}
Let $U=(\rho,\bmom,\mathcal E)^T$ contain density, momentum density $\bmom=\rho\bu$, and total energy per unit volume. For an ideal gas with unit gas constant, $p=(\gamma-1)(\mathcal E-|\bmom|^2/(2\rho))$ and $T_g=p/\rho$. On a triangle $\Omega_i$ with cell average $\bar U_i$ and outward unit normal $\boldsymbol n$, the compressible Navier--Stokes equations give
\begin{equation}
|\Omega_i|\frac{\dd\bar U_i}{\dd t}
=-\sum_{f\subset\partial\Omega_i}\int_f(F_n^c-F_n^v)\,\dd s .
\end{equation}
With $u_n=\bu\cdot\boldsymbol n$ the normal fluxes are
\begin{equation}
\begin{aligned}
F_n^c&=(\rho u_n,\ \bmom u_n+p\boldsymbol n,\ (\mathcal E+p)u_n)^T,\\
F_n^v&=(0,\ S\boldsymbol n,\ \bu\cdot S\boldsymbol n+\kappa\partial_n T_g)^T,\\
S&=\mu[\nabla\bu+(\nabla\bu)^T-\tfrac23(\nabla\cdot\bu)I],\quad
\kappa=\frac{\mu\gamma}{(\gamma-1){\rm Pr}} .
\end{aligned}
\end{equation}
For the periodic calculations we use $\gamma=1.4$. Except in the isentropic Euler test, we set dynamic viscosity $\mu=1/400$ and Prandtl number $\mathrm{Pr}=0.72$. At three Gauss points per face the convective flux is evaluated by the Roe solver.\cite{roe} For each acoustic speed $\lambda$ the solver replaces $|\lambda|$ by $(\lambda^2+\delta^2)/(2\delta)$ when $|\lambda|<\delta$, where $\delta$ is 0.05 times the Roe sound speed. The two physical viscous fluxes computed from the reconstructed states and gradients are averaged. The periodic calculations use classical fourth-order Runge--Kutta integration without limiting.

\subsection{Cubic variational reconstruction}
For each conservative component write $U_i(\bx)=\bar U_i+\sum_{l=1}^{9}a_{il}\varphi_{il}(\bx)$. The functions $\varphi_{il}$ are the nonconstant monomials through degree three in scaled centroid coordinates with their cell means subtracted. Across a face $f=L|R$ let $[\,\cdot\,]$ denote the difference of traces and $d_{LR}$ the distance between centroids, using the nearest periodic image. The coefficients minimize\cite{vr}
\begin{equation}\label{jump}
\mathcal J=\sum_f w_{f,g}\sum_{r=0}^3 w_{f,r}\,d_{LR}^{2r}
\int_f\sum_{|\beta|=r}[\partial^\beta U]^2\,\dd s .
\end{equation}
Here $\beta=(\beta_x,\beta_y)$ is a multi-index in physical Cartesian coordinates. Each distinct derivative occurs once, including $\partial_{xy}$ at order two. We fix $w_{f,g}=1$ and set $w_{f,r}=\tau_r>0$ on every face. A common multiplier cancels, so that $\tau_0=1$. Four Gauss points integrate the squared jumps exactly on straight edges. Stationarity gives
\begin{equation}\label{normal}
 A_\tau a=\tau_0 B\bar U,\qquad A_\tau=\sum_{r=0}^3\tau_r A_r .
\end{equation}
Each $A_r$ is the Gram matrix of the jumps at order $r$, including the distance factors. Only the value jump contains the prescribed means. Suppose that a variation with zero cell means has zero energy. All derivatives through order three then agree along each edge. At any interior point of that edge the two Taylor polynomials coincide, hence the neighboring cubics coincide identically. Connectivity extends this polynomial over the periodic covering of the mesh. A polynomial periodic in both directions is constant, and the zero means force this constant to vanish. Thus $A_\tau$ is positive definite. On irregular grids used for time integration its sparse factorization is reused for all components and time stages.

The same argument identifies the precise obstruction on a finite connected patch with no exterior terms. Let $P_3$ be the matrix of cell means of a basis of bivariate polynomials of total degree at most three. A zero-energy variation must be a single polynomial whose mean vector vanishes. Conversely every such polynomial defines a zero-energy variation. Hence the nullity is $10-\operatorname{rank}P_3$ and positive definiteness is equivalent to rank ten. Appendix~\ref{app:space} uses this criterion to examine spatial recovery independently of the vortex spectrum.

We compare the squared spectral coefficients of Huang et al. (HW) and the squared Taylor factors associated with Pan et al. (PW).\cite{huang,pan,aspect} In the convention of Eq.~\eqref{jump} these are
\begin{equation}
\begin{aligned}
\bt^{\rm HW}&=(1,0.5295^2,0.2117^2,0.2117^2),\\
\bt^{\rm PW}&=(1,1,1/4,1/36).
\end{aligned}
\end{equation}
The comparison isolates the derivative-order multipliers. Geometry factors, mixed-derivative counting, fluxes, and time integration are identical.

\begin{figure}[htbp]\centering
\includegraphics[width=.94\linewidth]{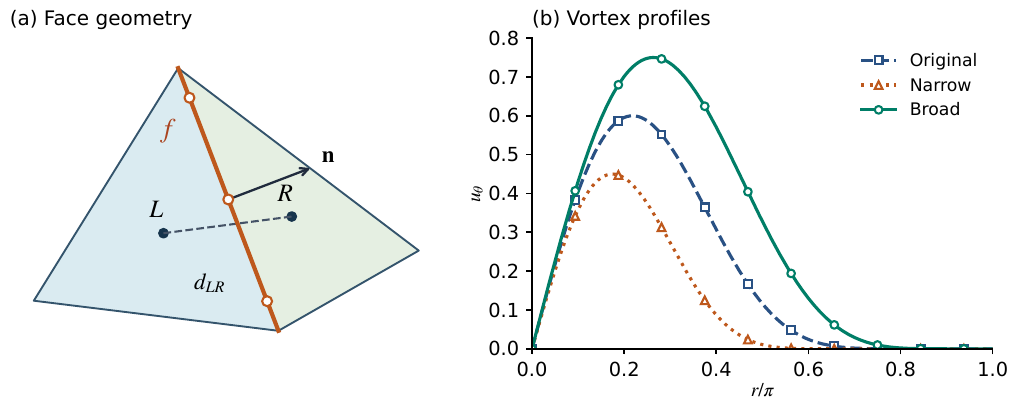}
\caption{(a) Adjacent triangles, centroids, and flux quadrature points. (b) Initial tangential speed from Eq.~\eqref{profile} for the three vortices in Table~\ref{profiles}.}\label{fig:face}
\end{figure}

Figure~\ref{fig:face}(a) distinguishes the distance used to scale the derivatives from the face length used for integration. Panel (b) gives the velocity profiles that set the length scales of the transport tests.

To evaluate the reconstruction weights, the author used Codex (OpenAI, CLI 0.179.0) to help write the solver and verification scripts, derive error estimates, design tests, and analyze numerical errors.

\section{Spectral optimization of reconstruction weights}\label{sec:opt}
\subsection{Dissipation and phase error in scalar advection}
Consider unit-speed advection on unit intervals. For a mode of phase $z=\exp(\ii\theta)\ne1$, normalize the mean of the cubic $P$ on $[0,1]$ to one. Let $a_j=P^{(j)}(0)$, $0\le j\le3$. Taylor expansion gives the jump vector $J=Da$, with $D_{ij}=1/(j-i)!-z\delta_{ij}$, taking the factorial term to be zero for $j<i$. The mean constraint becomes $\beta J=1$, where $\beta=b^TD^{-1}$ and $b_j=1/(j+1)!$. Minimizing $\sum_j\tau_j|J_j|^2$ by Cauchy--Schwarz gives
\begin{equation}
J_j=\frac{\overline{\beta_j}}{\tau_j C},\qquad C=\sum_{j=0}^3|\beta_j|^2/\tau_j .
\end{equation}
Reflection and complex conjugation together preserve the minimization problem. Uniqueness gives $P(0)=\overline{P(1)}$. Since $\beta_0=1/(1-z)$, the upwind symbol $\ell=-(1-z^{-1})P(1)$ satisfies $-2\Re\ell=(1-z^{-1})J_0=1/C$. Reducing any derivative penalty can only reduce this damping. Yet the finite-time error of a mode with numerical exponent $-\sigma-\ii\omega$ and exact exponent $-\sigma_e-\ii\omega_e$ satisfies
\begin{equation}\label{scalar}
\begin{aligned}
&|e^{-(\sigma+\ii\omega)T}-e^{-(\sigma_e+\ii\omega_e)T}|^2\\
&=(e^{-\sigma T}-e^{-\sigma_e T})^2
+4e^{-(\sigma+\sigma_e)T}\sin^2[(\omega-\omega_e)T/2].
\end{aligned}
\end{equation}
Even the first term has its minimum at the physical decay rate. The second depends on the distance traveled. We therefore optimize the transported field and retain all coupled modes on triangles.

\subsection{Fourier spectrum of a compact vortex}
On the $2\pi$-periodic square let $r$ be the shortest distance from the center, $R<\pi$ the support radius and $f=(1-r^2/R^2)_+$. For exponent $m$, peak azimuthal speed $\epsilon$, uniform translation $\bv$ and far-field sound speed $c=2$, prescribe
\begin{equation}\label{profile}
\begin{aligned}
\bu&=\bv+A(r/R) f^m\boldsymbol e_\theta,\qquad
 A=\epsilon\sqrt{2m+1}\,[1+1/(2m)]^m,\\
\rho^{\gamma-1}&=1-\frac{(\gamma-1)A^2 f^{2m+1}}{2(2m+1)c^2},
\qquad p=c^2\rho^\gamma/\gamma .
\end{aligned}
\end{equation}
Here $\boldsymbol e_\theta$ is the azimuthal unit vector. The pressure follows from radial force balance $\partial_r p=\rho|\bu-\bv|^2/r$. At first order in $\epsilon$, density and pressure perturbations vanish and the velocity perturbation is divergence free. It solves the advection--diffusion equation with diffusivity $\mu$ at unit background density. The Fourier coefficient at $\bk=(k_x,k_y)\ne0$, $k=|\bk|$, is perpendicular to $\bk$. Angular integration gives the Bessel function $J_1$ and the radial integral is
\begin{equation}
\int_0^1 s^2(1-s^2)^m J_1(as)\,\dd s
=2^m m!\,\frac{J_{m+2}(a)}{a^{m+1}},\qquad a=Rk .
\end{equation}
This identity follows by integrating the power series term by term using $\int_0^1 s^{2j+3}(1-s^2)^m\dd s=(j+1)!\,m!/[2(j+m+2)!]$. Thus the spectral weights are $\omega_{\bk}\propto[J_{m+2}(Rk)/(Rk)^{m+1}]^2$. We normalize their sum to one over one member of each conjugate pair with $0<k\le K$.

\subsection{Finite-time error on periodic triangulations}
Set $h=2\pi/H$. Split each square in a $2\times2$ patch into two triangles. The four patterns are the two parallel orientations and the two checkerboards. For each pattern use both regular vertices and a common set of periodic offsets uniform in $[-0.18h,0.18h]$ per coordinate (NumPy PCG64, seed 501). This gives eight patches indexed by $b$. A copy displaced by $\boldsymbol d$ carries phase $\exp(\ii\bk\cdot\boldsymbol d)$ in both Eq.~\eqref{normal} and the numerical flux. Each frequency therefore requires one reconstruction map $Y$ from eight means to 72 coefficients and one evolution matrix $L$ for 32 gas variables,
\begin{equation}
 A_\tau Y=\tau_0 B,\qquad L=L_{\rm mean}+\mathcal M(Y).
\end{equation}
$L_{\rm mean}$ is the contribution of the means to the linearized flux divergence with the sign of the evolution equation. The linear map $\mathcal M$ collects the reconstructed values and gradients. In variables $(p'/c,u',v',(p'-c^2\rho')/(c\sqrt{\gamma-1}))$ let $q$ be the eight cell means of $e^{\ii\bk\cdot\bx}(0,-k_y/k,k_x/k,0)^T$. Define $W$ by repeating each cell's area fraction four times on the diagonal. For a given patch and wave the terminal error is
\begin{equation}
d_{b,\bk}=e^{TL}q-q_e,\qquad
 q_e=e^{-T(\ii\bk\cdot\bv+\mu k^2)}q .
\end{equation}
Translation of the vortex by $\boldsymbol s$ multiplies the error of each wave by $e^{-\ii\bk\cdot\boldsymbol s}$. The mean of $e^{\ii(\bk-\boldsymbol l)\cdot\boldsymbol s}$ over the full square is zero for distinct integer vectors. Thus averaging the squared error over centers removes all cross terms, even when two waves have the same patch phase. Apart from a common amplitude factor, this gives
\begin{equation}\label{loss}
D_b(\bt)=\sum_{\bk}\omega_{\bk}\,d_{b,\bk}^*W d_{b,\bk},\quad
\Phi(\bt)=\frac18\sum_{b=1}^8\frac{D_b(\bt)}{D_b(\bt^{\rm HW})}.
\end{equation}
Normalizing each patch separately gives the same importance to a given fractional improvement on each triangulation. We use $H=24$, $T=1$, $m=8$, $R=0.9\pi$ and $\bv=(1,0.65)$. The 98 pairs for $K=8$ omit $1.625\times10^{-8}$ of the initial transverse energy by Parseval's identity. We also evaluate the objective at $K=12$ to check the effect of truncation on the evolved error.

For a binary diagonal label $\sigma_{ij}\in\{-1,1\}$ the mean nearest-neighbor product over the periodic horizontal and vertical bonds lies between $-1$ and $1$. The parallel patterns attain the upper endpoint and the checkerboards attain the lower one. Both signs of each pattern are retained since the mean velocity breaks rotational symmetry. This choice spans the endpoints of one connectivity statistic. The intermediate patterns provide a test at fixed weights in Sec.~\ref{sec:coherence}.

\begin{figure}[htbp]\centering
\includegraphics[width=.94\linewidth]{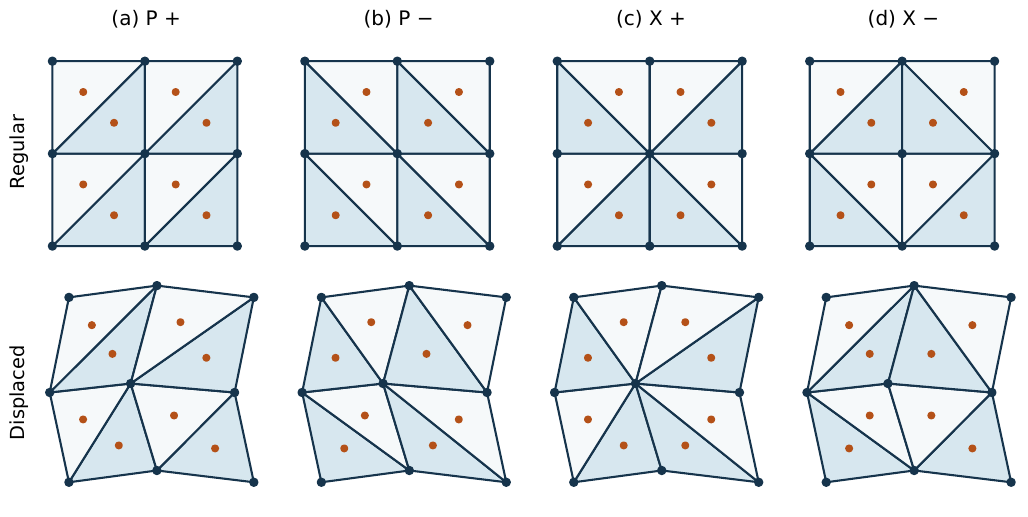}
\caption{The eight periodic patches in Eq.~\eqref{loss}. Columns fix the diagonals. The lower row repeats the same vertex displacements across all four columns. Dots mark triangle centroids.}\label{fig:patches}
\end{figure}

The two rows of Fig.~\ref{fig:patches} separate the effect of changing the diagonals from that of moving the vertices. Each patch contributes one term to the outer average.

\subsection{Constrained minimization}
Let $h_j=\tau_j^{\rm HW}$. To keep the penalties positive while allowing a finite change of scale, set
\begin{equation}\label{box}
 \tau_j=h_j e^{z_j-z_0},\qquad |z_j|\le\log 4,\quad 0\le j\le3 .
\end{equation}
The factor four specifies the search range. In normalized variables $r_j=\tau_j/h_j$, the feasible set is exactly $r_0=1$, $r_j>0$, $\max_j r_j\le16\min_j r_j$. Necessity follows by taking ratios. Conversely, $e^{z_j}=4r_j/\max_l r_l$ realizes any such vector. Hence each $r_j$ lies in $[1/16,16]$ and the set is compact. The reconstruction is nonsingular and all eight denominators in Eq.~\eqref{loss} are positive, so continuity guarantees existence of a minimum.

Variation of constants gives the Fr\'echet derivative of the exponential action.\cite{higham} Differentiating the reconstruction first, we obtain
\begin{equation}
\begin{aligned}
\delta Y&=A_\tau^{-1}[(\delta\tau_0)B-(\delta A_\tau)Y],\\
\delta d_{b,\bk}&=\int_0^T e^{(T-t)L}\mathcal M(\delta Y)e^{tL}q\,\dd t,\\
\delta D_b&=2\Re\sum_{\bk}\omega_{\bk}\,d_{b,\bk}^* W\delta d_{b,\bk}.
\end{aligned}
\end{equation}
The two exponentials distinguish the state at which a change in the weights acts from the propagation of its effect up to $T$. We use automatic differentiation and L-BFGS-B.\cite{lbfgs} In a directional check with a centered difference of step $5\times10^{-5}$ the two derivatives differed by $2.9\times10^{-9}$ or less. Starting from HW gives the following optimized weights (OW),
\begin{equation}\label{ow}
\boxed{\begin{aligned}
 \tau_0^{\rm OW}&=1,&\tau_1^{\rm OW}&=0.21037895530424924,\\
 \tau_2^{\rm OW}&=0.019323746270713274,&\tau_3^{\rm OW}&=0.002801055625 .
\end{aligned}}
\end{equation}
The entries multiply squared jumps directly. We use the same decimal vector on all grids. The objective is 0.269693 for OW, a reduction of 73.03\% relative to HW and 77.22\% relative to PW ($\Phi=1.183807$). At $K=12$ it is 0.269730 for OW without refitting.

The third-derivative penalty reaches $h_3/16$, fixing $z_0=\log4$ and $z_3=-\log4$. Three further initial points give losses within $2\times10^{-13}$ of the first. We first examine how the new penalties change the reconstruction, then certify the minimum independently of the optimizer stopping test.

\subsection{Reconstruction bounds and scalar dissipation}
\textbf{Proposition 1.} On any connected periodic triangulation of nondegenerate cells, let $a_H$ and $a_O$ be the HW and OW coefficients for the same means. Write the HW functional as $\|Ca-g\|_2^2$, absorbing the square roots of quadrature weights, distance factors and HW penalties into each row. With $y=Ca_H-g$ and $x=Ca_O-g$,
\begin{equation}\label{comp}
 \tfrac1{16} A_{\rm HW}\preceq A_{\rm OW}\preceq A_{\rm HW},
 \qquad \|x\|_2\le\tfrac{17}{8}\|y\|_2,\qquad
 \|a_O-a_H\|_{A_{\rm HW}}\le\tfrac{15}{8}\|y\|_2 .
\end{equation}
Here $\|v\|_A^2=v^TAv$. For the scalar upwind operator of Sec.~\ref{sec:opt}, let $\sigma_\tau=-\Re\ell_\tau$. At every $0<|\theta|\le\pi$,
\begin{equation}\label{relative}
 0<\frac{\sigma_{\rm OW}}{\sigma_{\rm HW}}<0.8496204,\qquad
 0<\frac{\sigma_{\rm OW}}{\sigma_{\rm PW}}<0.7560672 .
\end{equation}
Both ratios attain their maxima at $|\theta|=\pi$.

\emph{Proof.} If row $i$ is a jump of order $j$, put $d_i=\tau_j^{\rm OW}/\tau_j^{\rm HW}$ and $D_w=\operatorname{diag}(d_i)$. Then $A_{\rm HW}=C^TC$, $A_{\rm OW}=C^TD_wC$, and $1/16\le d_i\le1$. This proves the matrix bounds and limits the condition number of $A_{\rm HW}^{-1/2}A_{\rm OW}A_{\rm HW}^{-1/2}$ to 16. Comparing the two minima directly would give only $\|x\|_2\le4\|y\|_2$. To exploit stationarity, note that $x-y=C(a_O-a_H)$ and
\begin{equation}
 C^TD_w x=C^Ty=0,\qquad x^TD_w(y-x)=y^T(x-y)=0 .
\end{equation}
Seek a bound $M^2\|y\|_2^2-\|x\|_2^2\ge0$ by subtracting $\eta d_i x_i(y_i-x_i)$ in each row. The resulting quadratic form is nonnegative if $4M^2(\eta d-1)\ge\eta^2d^2$. The difference is concave in $d$, so it suffices to test the endpoints. Equating the two endpoint requirements gives $\eta=17$ and $M=17/8$. Explicitly,
\begin{equation}
\begin{aligned}
289y_i^2-64x_i^2={}&(32d_i x_i-17y_i)^2+64(16d_i-1)(1-d_i)x_i^2\\
 &+1088d_i x_i(y_i-x_i).
\end{aligned}
\end{equation}
The last term sums to zero. Since $\|C(a_O-a_H)\|_2^2=\|x\|_2^2-\|y\|_2^2$, the coefficient bound follows. Thus a sixteenfold decrease of the highest penalty permits a much smaller change when measured in the original jump norm.

For the scalar assertion, back substitution in $\beta D=b^T$ gives
\begin{equation}
\begin{aligned}
 \beta_0&=-1/(z-1),&\beta_1&=-\frac{z+1}{2(z-1)^2},\\
 \beta_2&=-\frac{z^2+4z+1}{6(z-1)^3},&
 \beta_3&=-\frac{(z+1)(z^2+10z+1)}{24(z-1)^4}.
\end{aligned}
\end{equation}
Set $s=\sin^2(\theta/2)$, $q=1-s$ and $(u,v,w)=(1/\tau_1,1/\tau_2,1/\tau_3)$. Substituting $|z-1|^2=4s$ and $z+z^{-1}=2-4s$ in $1/(2C)$ yields
\begin{equation}\label{damping}
\begin{aligned}
 \sigma_\tau&=1152s^4/P_\tau(s),\\
 P_\tau(s)&=576s^3+144us^2q+4vs(3-2s)^2+wq(3-s)^2\\
 &=(576+4v)s^3+(144u+24v+4w)s^2q+(36v+12w)sq^2+9wq^3 .
\end{aligned}
\end{equation}
Write the last line as $\sum_{j=0}^3 c_j^\tau s^{3-j}q^j$. For $B=\mathrm{HW},\mathrm{PW}$, the ratio $P_B/P_{\rm OW}$ is a weighted average of $c_j^B/c_j^{\rm OW}$ with nonnegative weights $c_j^{\rm OW}s^{3-j}q^j/P_{\rm OW}$. Direct rational comparison puts the largest ratio at $j=0$ in both cases. Thus the exact upper bound is $(576+4/\tau_2^B)/(576+4/\tau_2^{\rm OW})$, with equality only at $s=1$. Rounding outwards gives Eq.~\eqref{relative}. $\square$

\begin{figure}[htbp]\centering
\includegraphics[width=.94\linewidth]{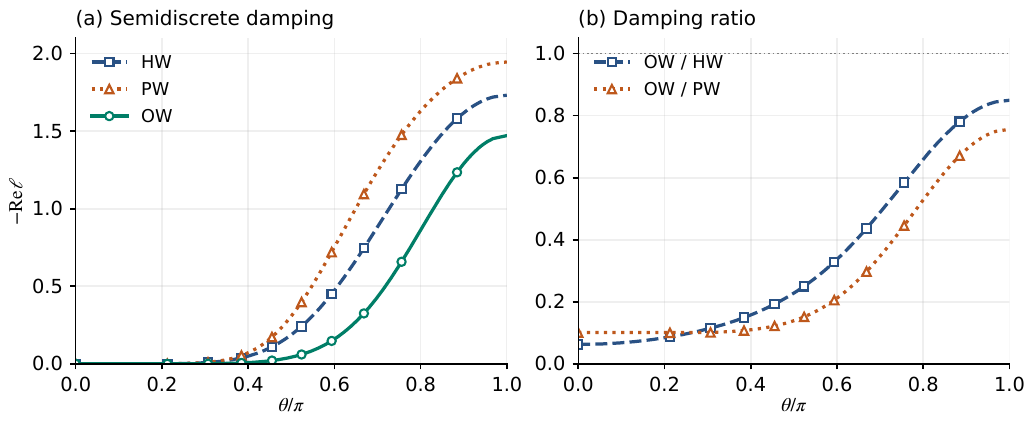}
\caption{Scalar upwind advection. Absolute damping and ratios evaluated from Eq.~\eqref{damping}. The ratios at zero are interpreted by continuity.}\label{fig:damping}
\end{figure}

Equation~\eqref{damping} also gives $\sigma_\tau=\tau_3\theta^8/2+O(\theta^{10})$. The long-wave coefficient depends only on the third derivative. At the shortest wave the second derivative alone distinguishes the three weights (Fig.~\ref{fig:damping}). Neither endpoint controls the phase term in Eq.~\eqref{scalar}.

\subsection{Local optimality of the weights}

\textbf{Proposition 2 (local optimality of the joint objective).} Write $\tau_j=c_j(1+x_j)$ for $j=1,2,3$. Here $c_j$ are rational coordinates used solely to locate the proof region, with $c_3=h_3/16$. Their exact values are specified in Appendix~\ref{app}. Put $u=(x_1,x_2)$, $t=x_3$, and $F(u,t)=\Phi(\bt)$. There is a unique minimum on the disk $\|u\|_2\le2^{-32}$, $t=0$. It is an interior point of that disk and a strict constrained local minimum of the full normalized problem. Denote its value by $\Phi_*$. The fixed decimal coefficients used to define OW obey
\begin{equation}\label{gap}
 0<\Phi(\bt^{\rm OW})-\Phi_*<10^{-15}.
\end{equation}

\emph{Proof.} The certified estimates in Appendix~\ref{app} give, on this disk,
\begin{equation}\label{boxbounds}
 \nabla_u^2 F(u,0)\succeq \lambda I,\quad
 \|\nabla_u F(0,0)\|_2<g,\quad
 \partial_t F(u,0)>0.04 ,
\end{equation}
where $\lambda=0.01$ and $g=10^{-12}$. Integrating the second derivative along the segment from zero to $u$ yields
\begin{equation}
 F(u,0)-F(0,0)\ge \tfrac{\lambda}{2}\|u\|_2^2-g\|u\|_2 .
\end{equation}
At radius $r=2^{-32}$ the right-hand side is positive since $\lambda r>2g$. Continuity on the closed disk gives a minimizer, the boundary estimate places it in the interior, and strict convexity gives uniqueness. Feasibility forces $t\ge0$, with both tangential coordinates free near the minimum. By continuity of the normal derivative and compactness, $F(u,t)>F(u,0)$ uniformly for sufficiently small $t>0$. This proves strict local minimality. Completing the square bounds $F(0,0)-\Phi_*$ by $g^2/(2\lambda)$. Independent interval evaluation of the deployed decimal vector and the center gives Eq.~\eqref{gap}. $\square$

The certificate concerns the stated neighborhood of the eight-patch objective at $K=8$. It leaves open the possibility of other minima elsewhere in the search region.

\subsection{Effect of mesh connectivity on spectral error}
Write $\langle x,y\rangle_W=x^*Wy$. Project the error onto the exact terminal wave $v=q_e/\norm{q_e}_W$, where $\norm{x}_W^2=\langle x,x\rangle_W$. With $\alpha=\langle v,d\rangle_W$, orthogonality gives
\begin{equation}
\norm{d}_W^2=(\Re\alpha)^2+(\Im\alpha)^2+\norm{d-\alpha v}_W^2 .
\end{equation}
The first two terms measure the in-phase and quadrature components. For small amplitude and phase errors they correspond to changes in strength and position along the incident wave. The last term includes all deviations outside its complex span.

\begin{figure}[tbp]\centering
\includegraphics[width=.94\linewidth]{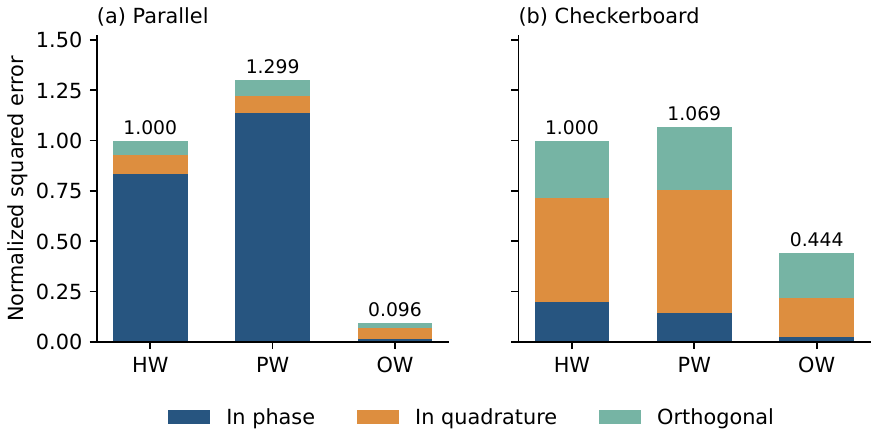}
\caption{Contributions to Eq.~\eqref{loss} at $K=8$. Each bar averages four patches after normalization by the total HW error on each patch. Numbers give the sum of the three contributions.}\label{components}
\end{figure}
On the parallel grids the in-phase contribution falls from 0.835 to 0.012 (Fig.~\ref{components}). It accounts for 91\% of the decrease relative to HW. On checkerboards the largest decrease is in quadrature, from 0.521 to 0.195. The orthogonal residual alone still contributes 0.226, more than twice the entire OW error on the parallel grids. This difference suggests a specific test of the linear model. Does the larger gain on parallel grids persist at finite amplitude when individual vertices are displaced independently?

We also checked all discrete phases of the eight repeated patches at $H=16,24,32,48$. Removing the four constant modes leaves $8H^2-4$ eigenvalues per grid. Over the 32 viscous spectra the largest real part is $-0.002355$ and the largest Runge--Kutta amplification modulus at $\Delta t=1/(6H)$ is 0.999992. Setting $\mu=0$ produces growing modes in every spectrum, with maximum real part 0.01347. Positive definiteness of reconstruction therefore gives no general stability guarantee for evolution. Even the viscous eigenvalue check allows transient amplification.\cite{tref}

\subsection{Sensitivity to the incident spectrum and the vortex center}\label{sec:coherence}

The average in Eq.~\eqref{loss} removes interference between waves. A vortex released at a particular point retains that interference. To test how much the averaging matters, we keep Eq.~\eqref{ow} fixed and allow each of the four squares to choose its diagonal independently. The two vertex sets in Fig.~\ref{fig:patches} then give 32 periodic triangulations, eight used in the optimization and 24 additional ones. Throughout this subsection $H=24$, $T=1$ and the physical parameters are those of Eq.~\eqref{loss}. We consider both the exponential of the semidiscrete generator and 144 classical Runge--Kutta steps of size $1/144$.

Let $P$ select either the full linearized state or the physical momentum perturbation $\bu'+\bv\rho'$. The area weights are repeated for the number of selected components. For complex transverse input amplitudes $a_{\bk}$ write $\mathcal D_{\tau,P}(a)$ for the area-weighted squared norm of the terminal error. Translation by one patch multiplies a wave by the character indexed by $\bk\bmod 12$. Summing over the $12\times12$ copies annihilates cross terms between different characters. If $D_{\tau,c}$ collects the projected error columns $P d_{b,\bk}$ of one class $c$, then
\begin{equation}\label{coherent}
 \mathcal D_{\tau,P}(a)=\sum_c a_c^*G_{\tau,c}a_c,\qquad
 G_{\tau,c}=D_{\tau,c}^*W_P D_{\tau,c}.
\end{equation}
Here $a_c$ collects the amplitudes in $c$ and $W_P$ contains the area fractions within one patch. The columns for Runge--Kutta propagation use the same exact reference $q_e$. Thus a uniform comparison for all amplitudes on a specified support is equivalent to a small Hermitian matrix inequality in every class.

\begin{figure}[tbp]\centering
\includegraphics[width=.99\linewidth]{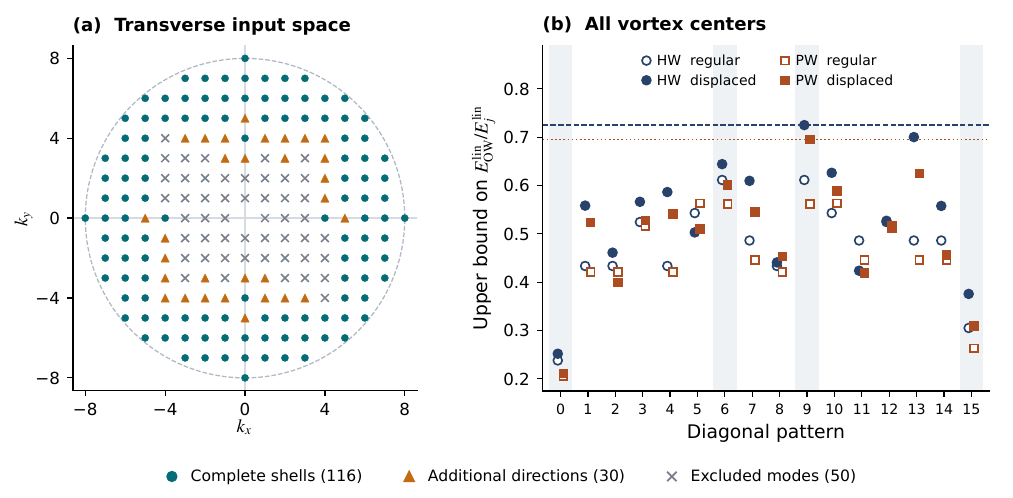}
\caption{Transfer of the fixed weights at $H=24$. (a) Signed Fourier modes in the disk used for optimization. Circles form complete shells. Adding the triangles preserves strict improvement with a smaller margin. A cross denotes a direction for which at least one comparison fails. (b) Upper bounds on the linear momentum error ratio over all vortex centers, taking the larger bound of the two time propagators. Bit $2i+j$ (starting at zero) of the pattern number selects the rising diagonal in square $(i,j)$ when set, for $i,j=0,1$. Shading identifies the four patterns used in the optimization.}\label{fig:support}
\end{figure}

\textbf{Proposition 3 (coherent transverse waves).}
Within $0<|\bk|\le8$, let $\mathcal S$ consist of the complete shells with
\begin{equation}\label{shellset}
 |\bk|^2\in\{16,26,29,34,36,37,40,41,45,49,50,52,53,58,61,64\}.
\end{equation}
For either projection and either time propagator, on each of the 32 triangulations, every nonzero input supported in $\mathcal S$ satisfies
\begin{equation}\label{shellbound}
 \mathcal D_{\rm OW,P}(a)<0.722846\,\mathcal D_{j,P}(a),
 \qquad j\in\{\mathrm{HW},\mathrm{PW}\}.
\end{equation}
The 116 signed wave vectors in $\mathcal S$ can be augmented by the 30 signed modes (15 conjugate pairs) marked in Fig.~\ref{fig:support}(a) if the factor is relaxed to 0.958147. These bounds apply to squared errors. The larger set is maximal among conjugation-symmetric coordinate supports giving strict improvement for all the stated comparisons.

\emph{Proof.} Three distinct lattice points in the same class would include two separated by at least $12\sqrt{2}>16$. Each nonempty class in the disk therefore has at most two columns. For either control $j$ we enclose the entries of $M=qG_{j,c}-G_{\rm OW,c}$. For a single column we test $M_{11}>0$. For a pair we additionally test
\begin{equation}
 M_{11}M_{22}>(\Re M_{12})^2+(\Im M_{12})^2 .
\end{equation}
The checks at the two reported factors give positive definiteness on the indicated supports. Every excluded conjugate pair has a single-wave comparison with a ratio above one. Keeping entire shells removes all directions on any shell containing such a pair. The two-column tests are essential after this selection because a positive diagonal alone does not control coherent superpositions. Appendix~\ref{app:coherence} describes the enclosures. $\square$

The compact vortex contains low frequencies outside $\mathcal S$. In particular, a bound for complete shells alone cannot explain the effect of moving its center. For the entire profile in Eq.~\eqref{profile} with $m=8$ and $R=0.9\pi$, let $E^{\rm lin}_j(\boldsymbol s)$ be the area mean of the Euclidean momentum error at center $\boldsymbol s$, evaluated to first order in $A$. This is the linear counterpart of Eq.~\eqref{err}. Retaining the physical phases and bounding the Fourier tail gives, for every center on each of the 32 triangulations,
\begin{equation}\label{centergain}
 E^{\rm lin}_{\rm OW}(\boldsymbol s)
 <\min\{0.725\,E^{\rm lin}_{\rm HW}(\boldsymbol s),
        0.695\,E^{\rm lin}_{\rm PW}(\boldsymbol s)\},
 \qquad A>0 .
\end{equation}
Figure~\ref{fig:support}(b) shows how much the upper bound changes with the diagonals. The two comparisons answer different physical questions. Equation~\eqref{shellbound} permits independent changes in wave strength and phase within its support. Equation~\eqref{centergain} keeps the complete vortex spectrum and permits every release position. The finite-amplitude tests below assess the additional effects of nonlinear transport.

\emph{Sensitivity to vertex motion.} The strict bounds also hold in an open neighborhood of each tested mesh, allowing different copies of the patch to move independently while preserving connectivity and the periodic domain. To see this, use the full grid operator before phase reduction. As long as triangles remain nondegenerate, the cell means, matrix entries and flux Jacobians vary continuously with the vertices. Invertibility of the reconstruction persists locally. The error differences in Eqs.~\eqref{shellbound} and~\eqref{centergain} are continuous on the compact unit sphere of input amplitudes and on the translation torus, respectively. Their strict margins therefore persist under sufficiently small vertex motions. This argument gives no lower bound on the permissible displacement.

\section{Numerical results and discussion}\label{sec:tests}

We test Eq.~\eqref{ow} at three levels. A trace calculation isolates the spatial reconstruction. Nonlinear vortex transport then tests the effect of the diagonals predicted in Sec.~\ref{sec:opt}. The remaining calculations examine changes in the type of motion and the transfer of the weights to a solid boundary. All use the same four coefficients.

\subsection{Spatial convergence on Delaunay meshes}
To isolate reconstruction, take $\phi=\sin x\cos y$, the normalized horizontal velocity of the Taylor--Green field. Perturb each lattice coordinate independently by a uniform displacement in $[-0.16h,0.16h]$ (seed 1021) and form the periodic Delaunay mesh. Integrate the two sine modes of $\phi$ over each cell. For face $f$ of length $|f|$, let $\mathcal Q_f$ be four-point Gauss integration and $\phi_L,\phi_R$ the two reconstructed traces. We measure
\begin{equation}
 E_f^2=\frac{\sum_f\mathcal Q_f[(\phi_L-\phi)^2+(\phi_R-\phi)^2]}{2\sum_f |f|},
 \qquad p_H=\log_2\frac{E_f(H/2)}{E_f(H)} .
\end{equation}
A common trace bias contributes even when the jump vanishes. We solve Eq.~\eqref{normal} by conjugate gradients\cite{cg} with the inverse diagonal $9\times9$ cell blocks as preconditioner, recomputing the relative residual before accepting a tolerance of $10^{-12}$. At $H=16$ the scaled coefficients agree with sparse factorization to $1.30\times10^{-12}$ in maximum norm. Tightening the tolerance to $10^{-13}$ at $H=128$ changes $E_f$ by less than $1.2\times10^{-8}$ in relative terms.

\begin{table}[htbp]\centering
\caption{Two-sided trace error on irregular meshes. The last column gives the order for OW.}\label{tab:space}
\small\setlength{\tabcolsep}{4pt}
\begin{tabular}{rrrrrr}\toprule
$H$ & Cells & HW & PW & OW & $p_H$\\\midrule
16 & 512 & $1.3709\times10^{-4}$ & $1.7699\times10^{-4}$ & $8.9106\times10^{-5}$ & ---\\
32 & 2048 & $7.4649\times10^{-6}$ & $9.7554\times10^{-6}$ & $4.9501\times10^{-6}$ & 4.170\\
64 & 8192 & $4.8261\times10^{-7}$ & $6.2981\times10^{-7}$ & $3.2669\times10^{-7}$ & 3.921\\
128 & 32768 & $3.0470\times10^{-8}$ & $4.0433\times10^{-8}$ & $2.0627\times10^{-8}$ & 3.985\\
256 & 131072 & $1.8936\times10^{-9}$ & $2.5194\times10^{-9}$ & $1.2788\times10^{-9}$ & 4.012\\
512 & 524288 & $1.1836\times10^{-10}$ & $1.5729\times10^{-10}$ & $8.0301\times10^{-11}$ & 3.993\\
\bottomrule\end{tabular}\end{table}
With 524288 triangles, the scalar solve involves 4718592 nonconstant coefficients. At this level OW lowers $E_f$ by 32.16\% and 48.95\% relative to HW and PW, respectively (Table~\ref{tab:space}). Its last three slopes lie between 3.98 and 4.02. The smaller trace error therefore persists in the fourth-order range. The next tests ask whether this advantage survives numerical flux evaluation and time integration.

\subsection{Computational meshes and error measures}
\begin{figure}[htbp]\centering
\includegraphics[width=.94\linewidth]{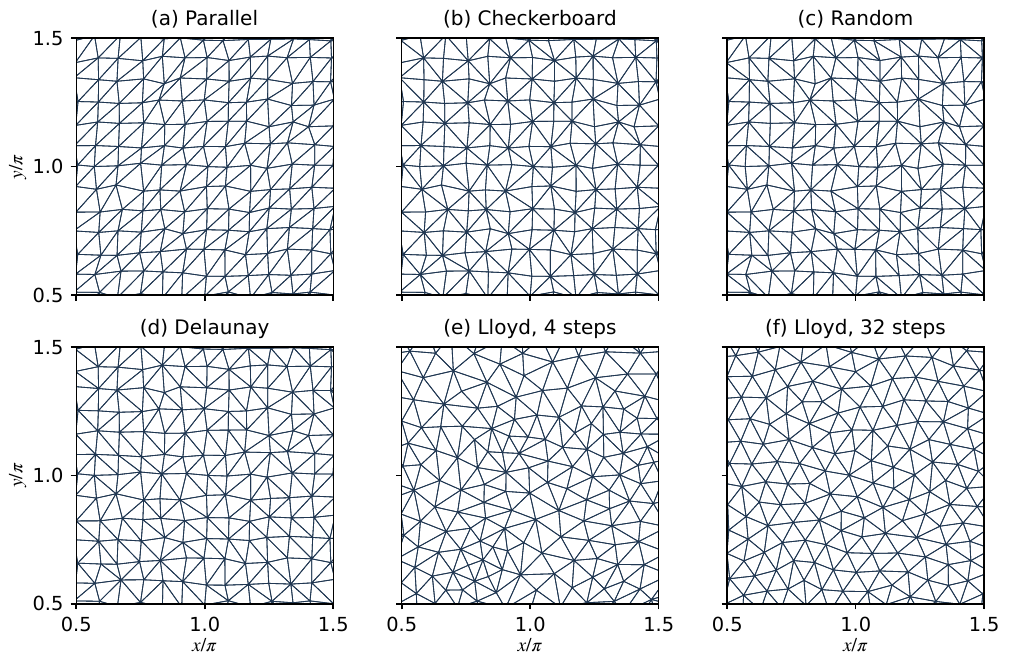}
\caption{Central quarter of the computational square at $H=24$. Panels (a)--(d) use the same displaced sites (seed 811). Panels (e) and (f) start from the same scattered sites (seed 931) and show two stages of Lloyd relaxation.}\label{fig:mesh}
\end{figure}

In the periodic flow tests we compare HW, PW and OW on identical meshes at $T=1$. The square $[0,2\pi]^2$ contains $2H^2$ triangles. Figure~\ref{fig:mesh} shows the two families of irregular meshes. On the first, a change of diagonal alters the cell neighbors while preserving the vertices. On the second, relaxation changes the spacing of initially scattered sites. Both families use $6H$ time steps.

Let $Q_i$ denote the reference mean on the actual triangle $\Omega_i$. For an analytic solution we integrate the profile directly. For a viscous flow we integrate a Fourier reference solution over the triangle.
For $w_i=|\Omega_i|/(2\pi)^2$ and momentum projection $\Pi_m$, define the primary error and its percentage reduction against $j\in\{\mathrm{HW},\mathrm{PW}\}$ by
\begin{equation}\label{err}
 E=\sum_i w_i\left|\Pi_m(\bar U_i-Q_i)\right|_2,\qquad
 G_j=100(1-E_{\rm OW}/E_j).
\end{equation}
This area mean of vector magnitudes tests a different quantity from the quadratic linear objective. We compute $G_j$ for each matched mesh and profile before taking medians. Resolutions, profiles, and triangulations can share points, so the medians describe these cases.

To isolate the rotating motion, define $k_i(U)=|\bmom_i-\rho_i\bv|^2/(2\rho_i)$ from the cell means. Let $\Delta k_i=k_i(\bar U)-k_i(Q)$. The following measures distinguish the spatial distribution of kinetic energy from the net error in its integral,
\begin{equation}
 K=\sum_i w_i|\Delta k_i|,\qquad B_K=\left|\sum_i w_i\Delta k_i\right|\le K .
\end{equation}
Both diagnostics use the same operation on the reference means, avoiding any dependence on a model for subcell kinetic energy.

On regular triangular meshes we double $H$ to measure convergence.\cite{celik} The six two-dimensional periodic flows use $2H$ time steps on these meshes. The longitudinal wave uses $6H$ steps with row symmetry. Appendix~\ref{app:flow} gives the implementation and reference checks. We distinguish the observed order on these regular sequences from the paired error reductions on irregular meshes.

\subsection{Viscous vortex transport}
The initial center $(2\pi-0.55,2\pi-0.25)$ places the vortex close to both periodic seams. Of the three profiles in Table~\ref{profiles}, only the shape and translation of the original vortex enter Eq.~\eqref{loss}. Its amplitude cancels in the normalization. The other profiles change both the core scale and the direction of travel.

\begin{table}[tbp]\centering
\caption{Initial vortices. The peak speed $\epsilon$ is measured in the translating frame.}\label{profiles}
\begin{tabular}{lcccrr}\toprule
Profile & $m$ & $R/\pi$ & $\epsilon$ & $V_x$ & $V_y$\\\midrule
Original &8&0.90&0.60&1.00&0.65\\
Narrow &8&0.72&0.45&0.80&$-0.90$\\
Broad &6&0.95&0.75&$-0.35$&0.95\\\bottomrule
\end{tabular}\end{table}

A viscous vortex changes shape. We obtain reference cell averages $Q_i$ by solving the same equations in the translating frame with a Fourier pseudospectral method, retaining $|k_x|,|k_y|<N/3$. After transformation back to the laboratory frame, the Fourier polynomial is integrated over the actual triangles. The original case uses $N=192$ with 768 time steps, checked against $N=128$ with 512 steps. The other two use $N=256$ with 2048 steps, checked against $N=192$ with 768 steps.

\subsubsection{Diagonal orientation}
Perturb each coordinate of an $H\times H$ periodic lattice independently within $\pm0.16h$. On the same points use parallel diagonals, checkerboards, independent diagonal choices with equal probability, and periodic Delaunay triangulation. We take $H=16,24,32$ for all four and $H=48$ for the first two. The refinement series uses seed 811. Three further vertex sets at $H=24$ use seeds 812--814. Random diagonals use the vertex seed plus 110000. There are 26 meshes in all.

\begin{figure}[tbp]\centering
\includegraphics[width=.96\linewidth]{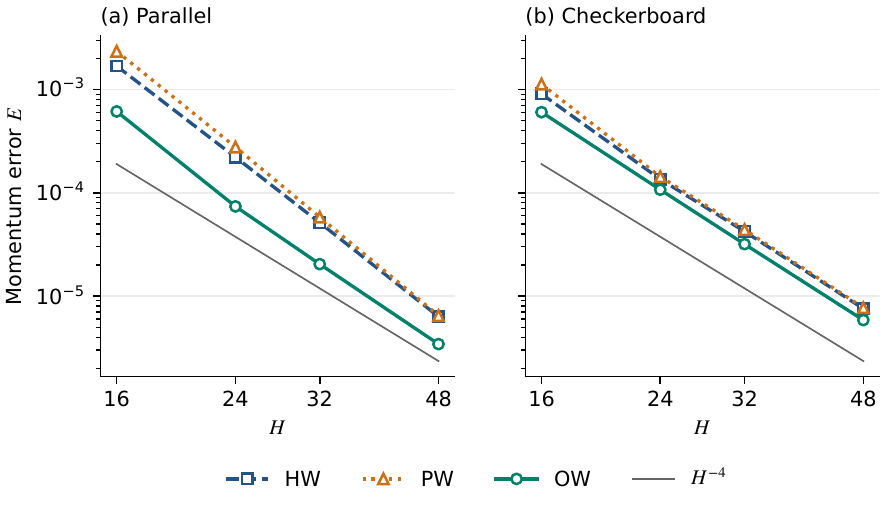}
\caption{Original vortex on independently displaced vertices, seed 811. The line of slope $-4$ is a guide. All three calculations on a given mesh use the same time step.}\label{conv}
\end{figure}

For OW the endpoint slope $\log[E(16)/E(48)]/\log 3$ is 4.72 on parallel grids and 4.22 on checkerboards (Fig.~\ref{conv}). On these nonnested sequences the error with OW decreases by factors of 180 and 103, respectively, as the nominal spacing decreases by a factor of three. At $H=48$, for example, $10^6E$ on parallel grids is 6.32, 6.47, and 3.42 for HW, PW, and OW, respectively.

\begin{figure}[tbp]\centering
\includegraphics[width=.91\linewidth]{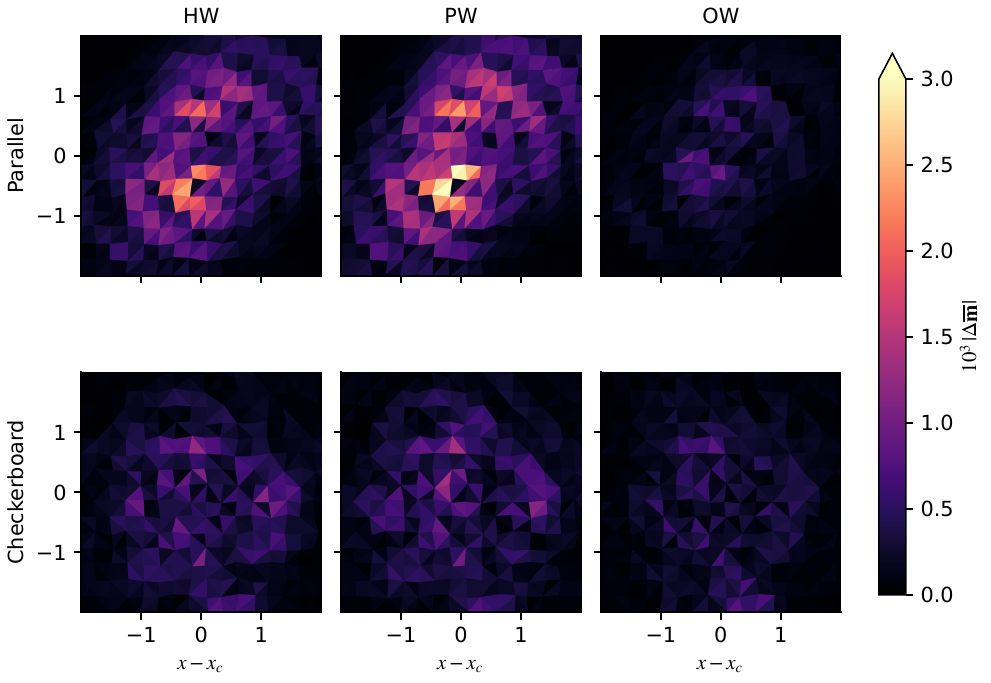}
\caption{Cellwise momentum error at $H=24$, seed 811. Coordinates are relative to the translated center. The two rows share the same vertices, color scale, and field of view. The plotted value is $10^3|\Pi_m(\bar U_i-Q_i)|_2$.}\label{field}
\end{figure}

Figure~\ref{field} isolates the effect of changing the diagonals. In the upper row two large regions of error on opposite sides of the core weaken under OW. In the lower row the error is spread around the core and remains visible after the weights change. The corresponding $10^6 E$ falls from 221.65 to 73.92 on the parallel mesh and from 135.49 to 107.31 on the checkerboard relative to HW.

\begin{table}[tbp]\centering
\caption{Original vortex. Median paired reductions in momentum error for each connectivity.}\label{tabone}
\begin{tabular}{lrrr}\toprule
Connectivity & Meshes & $G_{\rm HW}$ (\%) & $G_{\rm PW}$ (\%)\\\midrule
Parallel & 7 & 64.98 & 73.37\\
Checkerboard & 7 & 24.62 & 27.68\\
Random & 6 & 48.65 & 55.13\\
Delaunay & 6 & 50.57 & 55.91\\
\bottomrule\end{tabular}\end{table}

OW reduces $E$ on all 26 meshes (Table~\ref{tabone}). Its median gain over HW is 64.98\% on parallel grids and 24.62\% on checkerboards. The ordering predicted by the linear decomposition survives independent vertex perturbations and nonlinear evolution. For random and Delaunay triangulations, which did not enter the optimization, the gains over HW reach 48.65\% and 50.57\%, respectively. Thus one set of weights maintains its accuracy advantage through mesh refinement and changes in connectivity.

\subsubsection{Vortex size and translation velocity}
The narrow vortex concentrates the velocity gradient in a smaller core. The broad vortex has a larger peak speed and a different radial exponent. The two translations reverse different components of the original velocity. To test the combined change we use the four connectivities at $H=16,24,32$ with seed 821 and two additional realizations at $H=24$ with seeds 822 and 823. Both profiles run on each of the 20 meshes.

\begin{figure}[htbp]\centering
\includegraphics[width=.94\linewidth]{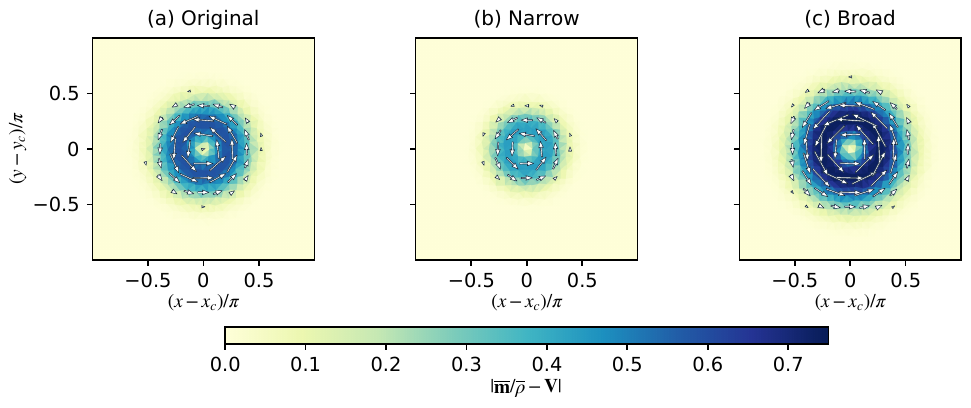}
\caption{OW velocity fields at $T=1$ on Delaunay grids with $H=32$. Colors give speed relative to the translation. Arrows sample the nearest cell and omit speeds below 0.08. The original and modified profiles use seeds 811 and 821, respectively.}\label{fig:profiles}
\end{figure}

Figure~\ref{fig:profiles} compares the terminal velocity in the translating frame. Centering each picture on the advected initial center removes the difference in mean transport. The narrow core occupies fewer cells at the same $H$, while the broad profile has higher speeds over a wider annulus.

\begin{table}[tbp]\centering
\caption{Changes in vortex profile and translation. The first two columns after the profile give median paired reductions in $E$. The last three report medians of $10^6 K$ on the same 20 meshes per profile.}\label{tabtwo}
\begin{tabular}{lrrrrr}\toprule
Profile & $G_{\rm HW}$ (\%) & $G_{\rm PW}$ (\%) & HW & PW & OW\\\midrule
Narrow &54.02&62.74&38.04&43.39&14.93\\
Broad &44.57&52.41&35.70&41.47&17.79\\\bottomrule
\end{tabular}\end{table}

For the narrow vortex, the median reductions in momentum error reach 54.02\% relative to HW and 62.74\% relative to PW (Table~\ref{tabtwo}). For the broad vortex the corresponding gains are 44.57\% and 52.41\%. In the translating frame, $K$ decreases by 59.36\% and 64.69\% for the narrow vortex and by 44.99\% and 51.23\% for the broad vortex, using medians of paired reductions. OW reduces both $E$ and $K$ in all 40 comparisons and reduces $B_K$ against both controls in 39. A single set of weights thus resolves the spatial distribution of kinetic energy more accurately across the two changes in vortex scale and direction.

\subsubsection{Scattered Delaunay meshes}
We next remove the lattice. For each $H=16,24,32,48$ we draw $H^2$ independent uniform sites in the periodic square using seeds 931--933. At each Lloyd iteration the sites move to the centroids of their periodic Voronoi cells.\cite{cvt} Delaunay triangulations after 4 and 32 iterations give two degrees of regularity at fixed cell count. Both changed profiles are advanced on all 24 meshes.
In Fig.~\ref{fig:mesh}(e,f), the minimum angle increases from $23.27^\circ$ to $37.35^\circ$ and the ratio of maximum to minimum area falls from 7.88 to 1.75. The same number of unknowns therefore samples substantially different distributions of cell size and shape.
\begin{figure}[tbp]\centering
\includegraphics[width=.96\linewidth]{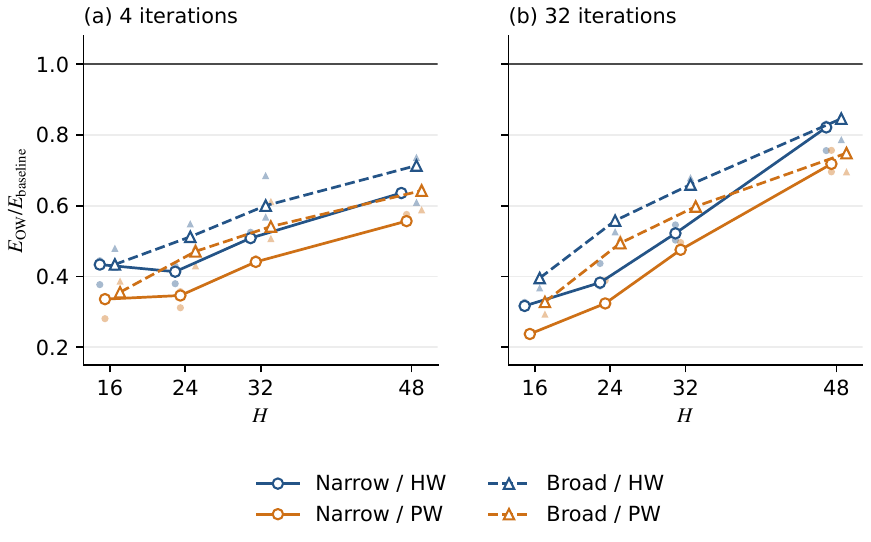}
\caption{Momentum error ratios on scattered meshes. Lines connect medians of three point sets. Small symbols show individual results. Abscissae are offset slightly to separate the four comparisons. The horizontal line denotes equal errors.}\label{cloud}
\end{figure}

Across the 48 pairs the median reductions in $E$ reach 47.66\% relative to HW and 52.63\% relative to PW. Figure~\ref{cloud} shows how the gain varies with resolution. After 32 iterations the narrow vortex retains median gains of 53.02\% and 56.98\% over all resolutions. For the broad vortex on these meshes the median gains over HW at successive resolutions are 60.44\%, 44.22\%, 34.01\%, and 15.41\%. For this profile the largest relative gains occur when few cells span the core. Even at $H=48$ all three point sets retain an advantage.

\begin{figure}[htbp]\centering
\includegraphics[width=.94\linewidth]{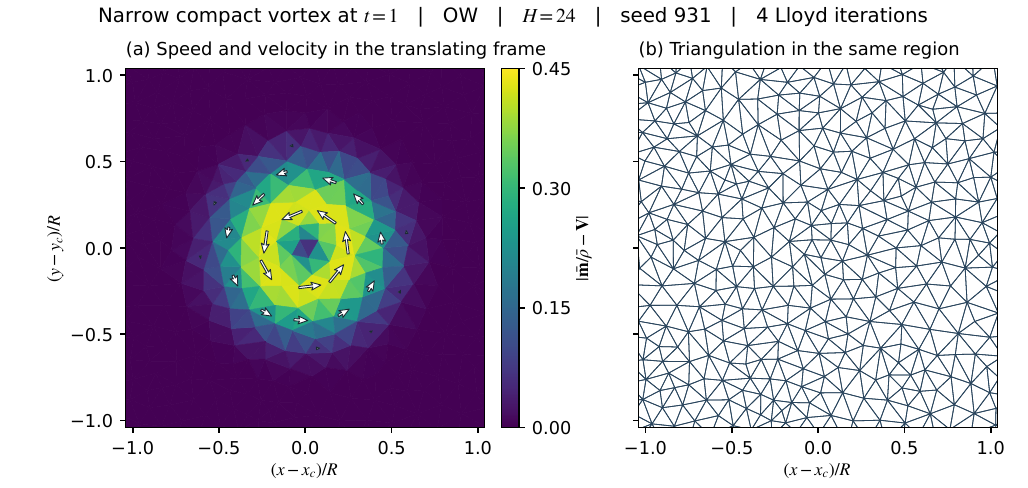}
\caption{Narrow vortex on a scattered Delaunay mesh at $T=1$. The speed and the grid share the same coordinates relative to the translating center.}\label{fig:cloudflow}
\end{figure}

Figure~\ref{fig:cloudflow} shows how a small number of irregular cells resolve the annular region of high speed. The terminal momentum error on this mesh is $1.201\times10^{-4}$.

The same trend holds for the local kinetic energy. OW reduces $K$ in all 48 comparisons, with median reductions of 51.62\% and 54.72\%. In 45 comparisons the integrated bias $B_K$ also falls relative to both controls. The two diagnostics are complementary because positive and negative errors cancel in the integral. Taken together, the 26 original, 40 modified and 48 scattered-mesh tests show that the gain in momentum accuracy survives changes in vortex scale, translation and point distribution.

\subsubsection{Directional dependence at constant speed}
The preceding changes in the vortex profile also changed its velocity. To isolate direction, retain the original profile, amplitude and center, and prescribe
\begin{equation}
 \bv_j=\sqrt{1+0.65^2}(\cos\theta_j,\sin\theta_j),\qquad
 \theta_j=j\pi/4,\quad j=0,\ldots,7 .
\end{equation}
We fix a new set of displaced vertices at $H=24$ (seed 2301) for all eight directions and use parallel and checkerboard diagonals. For each direction the viscous reference in the translating frame is shifted by $\bv_jT$ and transformed to laboratory momentum before cell integration. These sixteen comparisons are separate from the 114 profile and mesh comparisons.
\begin{figure}[htbp]\centering
\includegraphics[width=.94\linewidth]{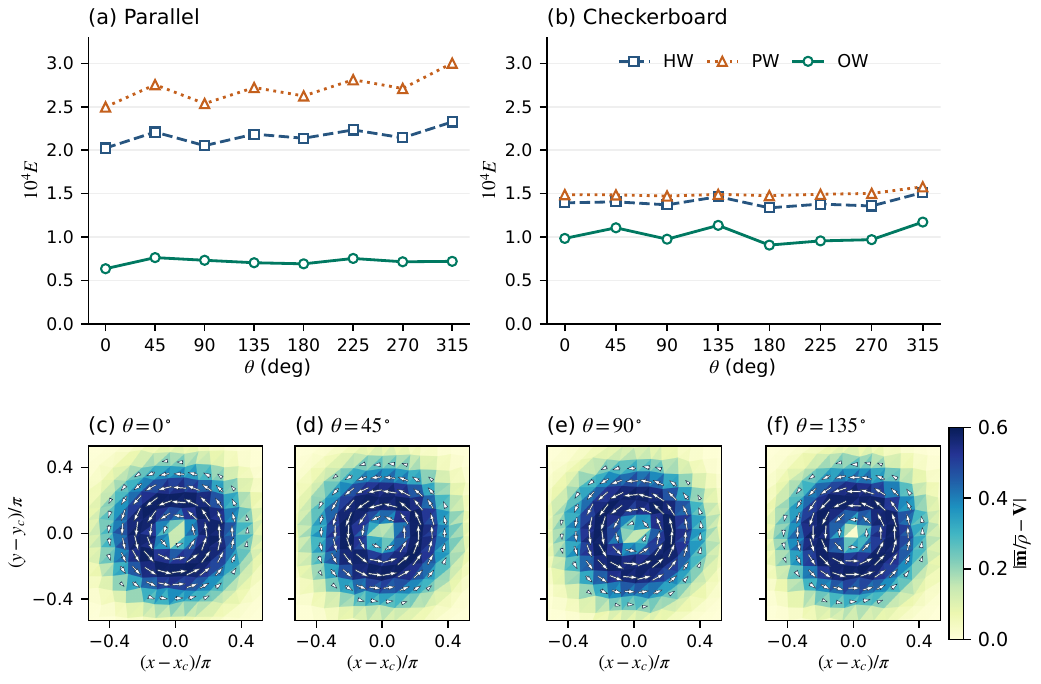}
\caption{Angular dependence of momentum error on two triangulations of the same points. Panels (c)--(f) show the speed and velocity vectors relative to the vortex translation at $T=1$ on the parallel grid with OW.}\label{fig:angle}
\end{figure}

Figure~\ref{fig:angle} shows a reduction in $E$ for every direction on both meshes. Relative to HW, the reductions span 64.30--69.01\% on parallel grids and 21.25--32.08\% on checkerboards. Relative to PW the intervals are 71.11--76.00\% and 23.93--38.55\%. The intervals remain disjoint even as the translation rotates through all four quadrants. Thus the larger reduction on parallel grids is not specific to the direction used in Eq.~\eqref{loss}.

\subsection{Taylor--Green vortex}
The compact vortices combine rotation and translation. A complementary test sets $\bv=0$ and recovers the velocity profile used in Table~\ref{tab:space}.

The two-dimensional Taylor--Green field\cite{taylor,antuono} contains counterrotating vortices with zero mean translation. Set $\rho=1$, $A=0.5$, $p_0=4/\gamma$, and
\begin{equation}
\begin{aligned}
\bu&=A(\sin x\cos y,-\cos x\sin y),\\
p&=p_0+\tfrac14 A^2(\cos 2x+\cos 2y).
\end{aligned}
\end{equation}
The initial pressure gradient balances the convective acceleration. Compressible evolution with heat conduction requires a reference solution of the energy equation. We therefore use a Fourier solution with $128^2$ points and 768 steps, checked against $64^2$ points and 256 steps.

We use parallel, checkerboard and Delaunay triangulations of the same displaced vertices at $H=16,24,32,48$ (seed 1021). The three tests that follow use the same twelve meshes. For the field plots we selected the finest displaced Delaunay mesh after examining the errors. All four flows show a reduction on this common grid. Table~\ref{tab:selected} quantifies those examples and Table~\ref{benchmarks} summarizes the full set of displaced meshes.

\begin{figure}[htbp]\centering
\includegraphics[width=.94\linewidth]{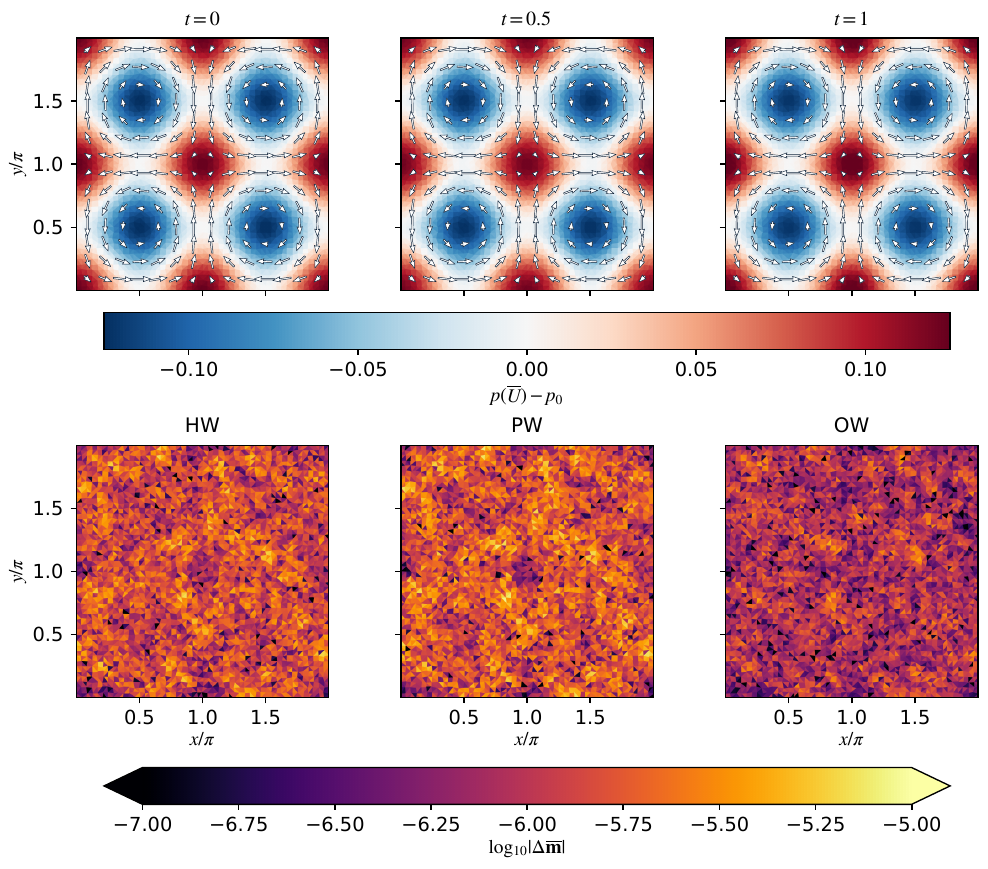}
\caption{Taylor--Green vortex. Color shows $p(\bar U)-p_0$ and arrows show velocity. Upper row, OW at $t=0,0.5,1$ on the $H=48$ Delaunay mesh. Lower row, $\log_{10}|\Delta\bar{\bmom}|$ at $T=1$ with a common scale.}\label{fig:fieldTGV}
\end{figure}

\begin{table}[htbp]\centering
\caption{Selected Delaunay mesh with 4608 triangles. The three error columns give $10^j E$ and the last two give percentage reductions.}\label{tab:selected}
\small\setlength{\tabcolsep}{4.5pt}
\begin{tabular}{lrrrrrr}\toprule
Flow & $j$ & HW & PW & OW & $G_{\rm HW}$ & $G_{\rm PW}$\\\midrule
Taylor--Green & 7 & 16.00 & 18.32 & 9.960 & 37.76 & 45.63\\
Isentropic & 5 & 8.234 & 10.31 & 3.905 & 52.58 & 62.13\\
Double shear & 5 & 9.687 & 11.15 & 6.167 & 36.34 & 44.68\\
Sound wave & 8 & 1.462 & 1.265 & 1.149 & 21.39 & 9.14\\
\bottomrule\end{tabular}\end{table}

The pressure minima in Fig.~\ref{fig:fieldTGV} mark the vortex centers. At $H=48$ the Delaunay errors $10^6 E$ are 1.600, 1.832 and 0.996 for HW, PW and OW, respectively (Table~\ref{tab:selected}). The decrease occurs on all twelve displaced meshes, with median reductions of 37.71\% and 46.23\% in $E$ and 38.39\% and 48.47\% in $K$. The simultaneous improvement in the momentum and kinetic energy fields on displaced meshes thus persists when the mean translation vanishes.

\begin{figure}[htbp]\centering
\includegraphics[width=.94\linewidth]{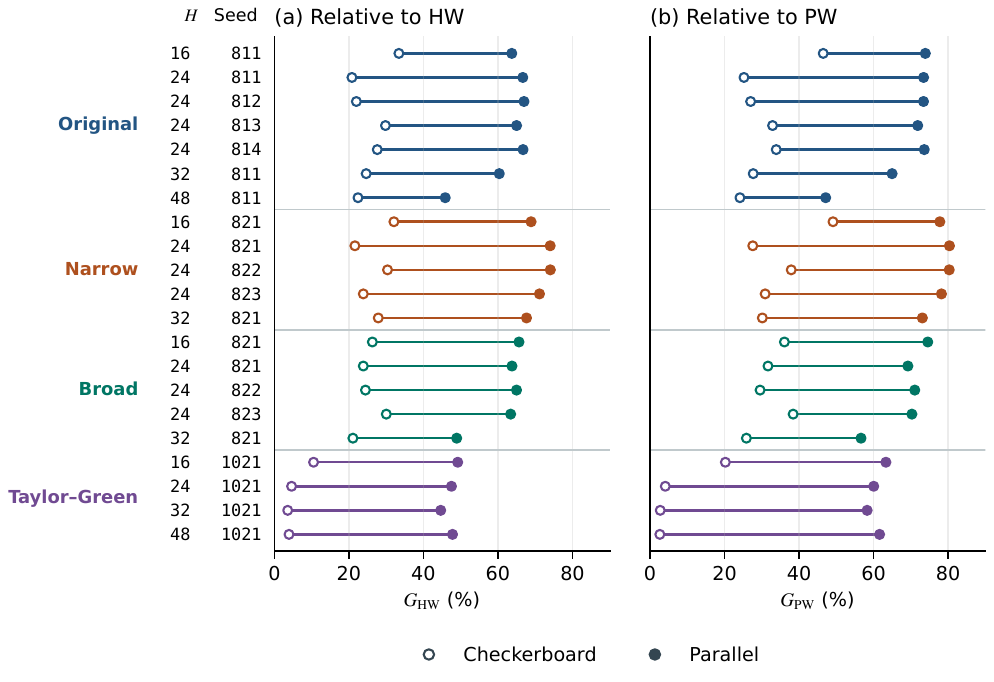}
\caption{Comparison at fixed vertices. A line joins two reductions on the same point set with the same physical initial data. Its length gives the change in percentage points caused by switching the diagonals.}\label{fig:diagonals}
\end{figure}

A direct test of the spectral prediction is possible whenever two triangulations share every vertex. For each control $j$ we form the within-pair difference
\begin{equation}
 \Delta G_j=G_j^{\rm parallel}-G_j^{\rm checkerboard}.
\end{equation}
There are seven such pairs for the original profile, five each for the narrow and broad profiles and four for Taylor--Green. We count each pair once and omit the angular sweep here. All 21 differences are positive against each control (Fig.~\ref{fig:diagonals}). Their medians are 39.78 and 41.51 percentage points for HW and PW. The connectivity effect predicted by the transverse waves therefore persists for a stationary vortex array as well as for translating cores.

\subsection{Vortical, shear, and acoustic disturbances}
The incident waves in Eq.~\eqref{loss} are transverse and decay by viscosity. The following tests change three features of this model in turn. The isentropic vortex removes viscous diffusion, the double shear layer concentrates transverse gradients in two narrow bands, and the sound wave changes the polarization to longitudinal.

\subsubsection{Isentropic vortex}
For the isentropic vortex test\cite{yee} let $(X,Y)$ denote the shortest periodic displacement from $(\pi+t,\pi+t)$ divided by $\pi/8$. Define $b=5\exp[(1-X^2-Y^2)/2]/(2\pi)$. The translating profile is
\begin{equation}
\bu=(1-bY,1+bX),\qquad
\rho=\left(1-\frac{\gamma-1}{2\gamma}b^2\right)^{1/(\gamma-1)},\qquad
p=\rho^\gamma .
\end{equation}
This is an exact translating solution in the plane. The periodic continuation introduces a tangential velocity jump below $3\times10^{-13}$ at the nearest-image cut, eight core scales away. We integrate the initial and final profiles over each cell with an 18-point Gauss rule in each collapsed coordinate. Reducing the rule to 14 points changes the means by less than $2\times10^{-14}$.

\begin{figure}[htbp]\centering
\includegraphics[width=.94\linewidth]{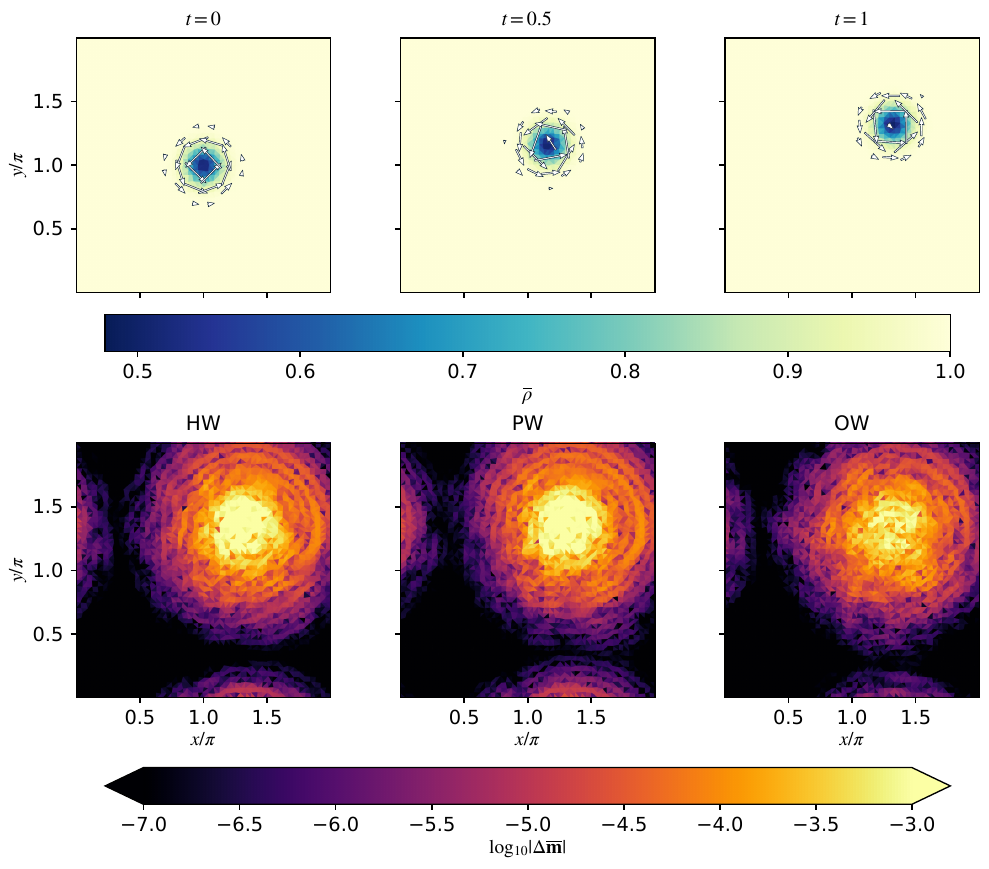}
\caption{Isentropic vortex. Cell density and velocity relative to $(1,1)$. Upper row, OW at $t=0,0.5,1$ on the $H=48$ Delaunay mesh. Lower row, $\log_{10}|\Delta\bar{\bmom}|$ at $T=1$ with a common scale.}\label{fig:fieldYee}
\end{figure}

The density minimum in Fig.~\ref{fig:fieldYee} travels along the diagonal. OW reduces the terminal error relative to both controls on eleven of the twelve displaced meshes (Table~\ref{tab:selected}). On the $H=48$ Delaunay grid the reductions are 52.58\% and 62.13\%. On regular meshes, $E_{\rm OW}$ falls from $2.49\times10^{-4}$ at $H=32$ to $2.54\times10^{-8}$ at $H=256$. This measures the accuracy of convection to $T=1$. The growing inviscid modes in Sec.~\ref{sec:opt} limit the inference to finite times.

\subsubsection{Double shear layer}
\begin{figure}[htbp]\centering
\includegraphics[width=.94\linewidth]{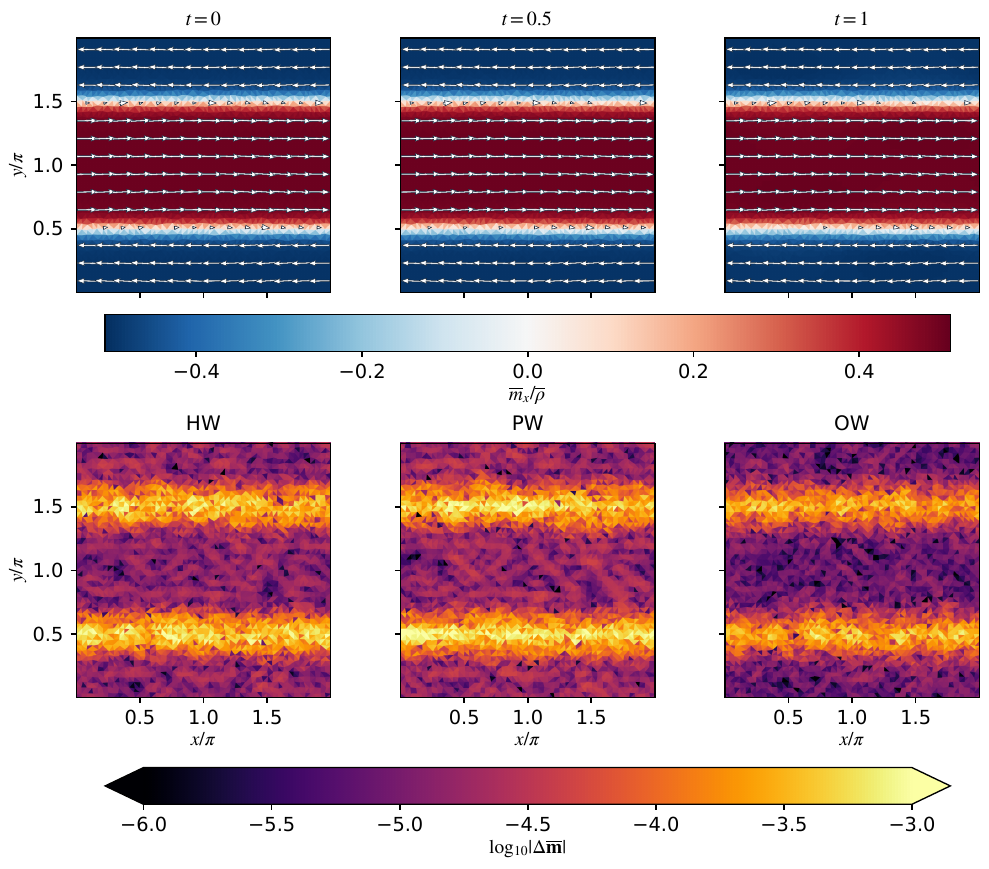}
\caption{Double shear layer. Horizontal velocity and velocity vectors. Upper row, OW at $t=0,0.5,1$ on the $H=48$ Delaunay mesh. Lower row, $\log_{10}|\Delta\bar{\bmom}|$ at $T=1$ with a common scale.}\label{fig:fieldDSL}
\end{figure}

A smooth periodic variant of the double shear layer\cite{shear} places opposite velocity gradients at $y=\pi/2$ and $3\pi/2$. We use
\begin{equation}
\rho=1,\quad p=p_0,\quad
u=-0.5\tanh[(30/2\pi)\cos y],\quad v=0.025\sin x .
\end{equation}
The cosine connects the two layers smoothly and retains the center slope of a hyperbolic tangent of thickness $1/30$ in unit-square coordinates. The comparison at $T=1$ tests early shear evolution. We use $192^2$ Fourier points and 768 steps, with $128^2$ points and 512 steps for comparison.
Figure~\ref{fig:fieldDSL} shows the two layers before large-scale roll-up. The terminal errors are strongest in and around the velocity transitions.

\begin{figure}[tbp]\centering
\includegraphics[width=.94\linewidth]{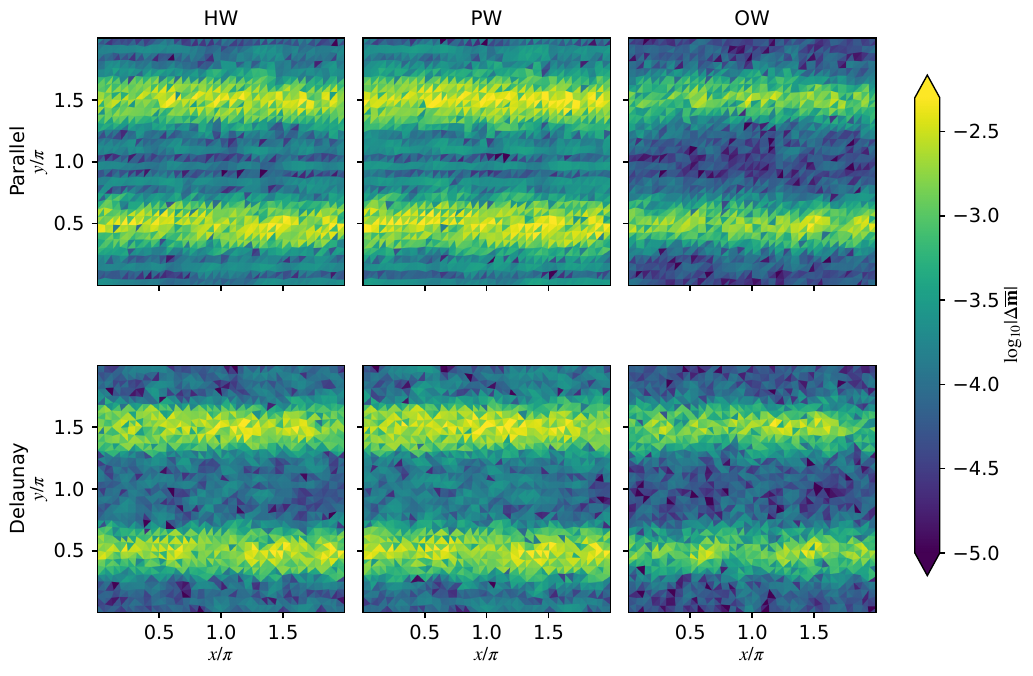}
\caption{Double shear layer at $H=32$ and $T=1$. The logarithm of the cell momentum error on parallel and Delaunay triangulations of identical vertices. The color scale is common to all six panels.}\label{shearfields}
\end{figure}

At $H=32$ the two connectivities in Fig.~\ref{shearfields} give reductions of 42.56\% and 56.56\% on the parallel grid and 37.15\% and 49.18\% on the Delaunay grid. To locate the contribution of the layers, we restrict Eq.~\eqref{err} to centroids within $\pi/8$ of either initial layer center. The two bands occupy 25.2\% of the Delaunay grid area and account for 74.6\% of the reduction relative to HW. This concentration identifies the shear regions as the main source of the improvement.

The six joint reductions on displaced meshes occur on parallel and Delaunay grids at $H=24,32,48$. At $H=48$ the reductions on the parallel mesh reach 47.84\% and 59.05\%. On the regular mesh with 32768 triangles they reach 82.07\% and 69.09\%. The dependence on connectivity is stronger here than for either vortex.

\subsubsection{Acoustic wave propagation}
A right-moving acoustic perturbation probes a longitudinal mode absent from the incident spectrum in Eq.~\eqref{loss}.\cite{sound} For $a=0.01\sin x$ and $p_0=4/\gamma$, initialize $(\rho,u,v,p)=(1+a,2a,0,p_0+4a)$. The wave is one dimensional in the continuum and is advanced on the full two-dimensional triangulation. The viscous Fourier reference uses $64^2$ points and 256 steps, checked against $32^2$ points and 128 steps.

\begin{figure}[htbp]\centering
\includegraphics[width=.94\linewidth]{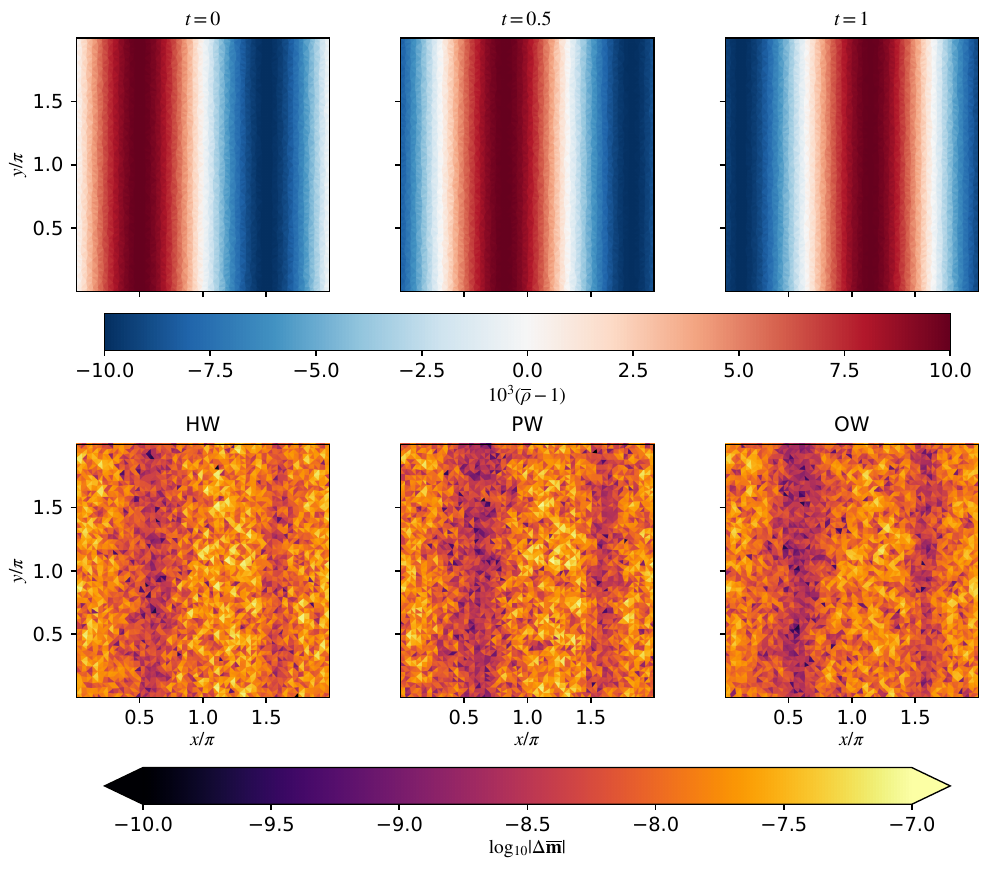}
\caption{Traveling sound wave. Color shows $10^3(\bar\rho-1)$. Upper row, OW at $t=0,0.5,1$ on the $H=48$ Delaunay mesh. Lower row, $\log_{10}|\Delta\bar{\bmom}|$ at $T=1$ with a common scale.}\label{fig:fieldWAVE}
\end{figure}

The nearly vertical bands of density in Fig.~\ref{fig:fieldWAVE} contrast with the variation of the cell errors in both directions. On displaced meshes the error decreases relative to HW on all twelve grids. The median reductions relative to PW are 40.77\% for parallel diagonals and 11.66\% for Delaunay connectivity. These eight meshes account for the joint reductions in Table~\ref{benchmarks}.

\subsection{Grid refinement and sensitivity to connectivity}
Table~\ref{benchmarks} puts the selected fields in context. The error decreases relative to both controls in 37 of the 48 comparisons. A rotating core gives a more consistent gain across triangulations than a shear layer. In particular the median gain for double shear against HW is 1.19\%, whereas the reduction on the displayed Delaunay grid is 36.34\%. The spatial concentration of the improvement and its frequency across meshes measure different properties.

\begin{table}[tbp]\centering
\caption{Independent flows on displaced vertices. Median paired reductions in $E$ and the number of meshes on which OW gives the smallest $E$.}\label{benchmarks}
\begin{tabular}{lrrc}\toprule
Flow & $G_{\rm HW}$ (\%) & $G_{\rm PW}$ (\%) & Count\\\midrule
Taylor--Green vortex &37.71&46.23&12/12\\
Isentropic vortex &43.39&57.01&11/12\\
Double shear layer &1.19&20.50&6/12\\
Sound wave &23.09&11.66&8/12\\\bottomrule
\end{tabular}\end{table}

Table~\ref{tab:order} gives the observed order $p_H=\log_2[E(H/2)/E(H)]$ on the two finest regular grids for each flow. The three compact vortices yield OW slopes from 4.030 to 4.060. The sound wave retains fourth-order convergence at $H=512$. The ranking of the errors can change under refinement. We therefore restrict the reported gains to the tested mesh families and resolutions.

\begin{table}[htbp]\centering
\caption{Regular-grid refinement. The two error columns give $10^j E_{\rm OW}$. The final three columns give $p_H$ for the indicated weights. The sound wave uses row symmetry.}\label{tab:order}
\small\setlength{\tabcolsep}{4pt}
\begin{tabular}{lrrrrrrr}\toprule
Flow & $H$ & $j$ & $E(H/2)$ & $E(H)$ & HW & PW & OW\\\midrule
Original & 128 & 8 & 73.417 & 4.4029 & 4.388 & 4.299 & 4.060\\
Narrow & 128 & 8 & 93.241 & 5.7074 & 4.430 & 4.710 & 4.030\\
Broad & 128 & 8 & 48.764 & 2.9797 & 4.314 & 4.474 & 4.033\\
Taylor--Green & 128 & 9 & 37.111 & 2.2756 & 4.150 & 4.251 & 4.028\\
Isentropic & 256 & 8 & 42.649 & 2.5407 & 4.947 & 4.422 & 4.069\\
Double shear & 128 & 7 & 39.930 & 3.0788 & 3.476 & 5.419 & 3.697\\
Sound wave & 512 & 13 & 36.375 & 2.2732 & 4.046 & 3.994 & 4.000\\
\bottomrule\end{tabular}\end{table}
\subsection{Wall-vorticity reconstruction on a NACA 0012 airfoil}

The periodic tests couple neighboring triangles through two-sided jumps. A solid wall tests a different property of the weights, namely the accuracy of a one-sided velocity derivative. We consider steady laminar flow past the sharp trailing-edge NACA 0012 airfoil\cite{naca} at zero incidence and $\mathrm{Re}_c=1000$. The chord $c$ and free-stream speed $U_\infty$ are unity. We first reconstruct wall vorticity from a common reference flow to isolate the effect of the weights. We then insert each reconstruction into the steady equations and solve again.

\subsubsection{Wall boundary condition}
We solve the two-dimensional incompressible equations for the streamfunction $\psi$ and vorticity $\omega$ on the symmetric upper half domain,
\begin{equation}
 \nabla^2\psi=-\omega,\quad
 \psi_y\omega_x-\psi_x\omega_y=\mathrm{Re}_c^{-1}\nabla^2\omega,\quad
 \bu=(\psi_y,-\psi_x).
\end{equation}
A fourth-order mapped finite difference scheme discretizes the interior equations. Only the wall closure uses the derivative penalties. With $x+\ii y=f+[\xi+\ii(b(\xi)+s)]^2$, the upper wall lies at $s=0$ and $f$ is the parabolic focus. Set $\psi=\psi_s=0$ there. Put $J=4[\xi^2+(b+s)^2]$. The wall relation follows by taking the Laplacian in the mapped coordinates,
\begin{equation}
 \omega_w=-\left.\frac{1+(b')^2}{J}\right|_{s=0}\psi_{ss}(\xi,0).
\end{equation}

Let $v(s)=\psi_s(\xi,s)$ at fixed $\xi$. The first six intervals have widths $\Delta s_k=d\,1.3^{k-1}$, where $d=\Delta s_1$. We denote the scaled first spacing by $h_s=\sqrt{\mathrm{Re}_c}\,d$. This parameter specifies a mapped distance. The physical thickness varies along the surface. With $s_0=0$ and $s_k=\sum_{l=1}^k\Delta s_l$, we obtain the interval means directly from the streamfunction,
\begin{equation}
 \bar v_k=\frac{\psi(\xi,s_k)-\psi(\xi,s_{k-1})}{\Delta s_k},\qquad
 v(0)=0 .
\end{equation}
Six cubics minimize the one-dimensional version of Eq.~\eqref{jump} over the five internal interfaces, subject to the six means and the wall value. The first derivative of the innermost polynomial defines a linear functional
\begin{equation}\label{eq:wallrow}
 D_\tau v=\frac{1}{d}\sum_{k=1}^6\alpha_k^\tau\bar v_k
 \simeq\psi_{ss}(\xi,0).
\end{equation}
The dimensionless coefficients $\alpha_k^\tau$ depend on the penalty vector and the stretching ratio. We use the same penalties as in the periodic calculations.

\begin{figure}[htbp]\centering
\includegraphics[width=.97\linewidth]{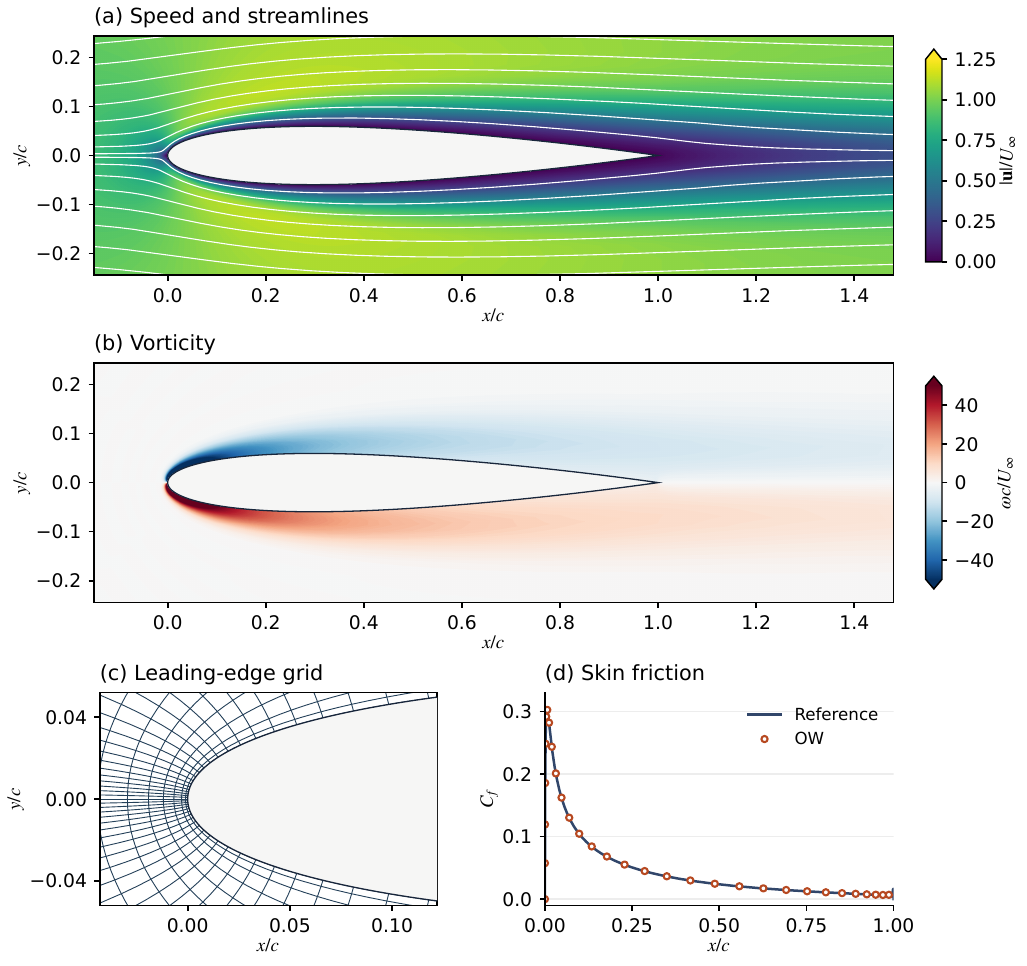}
\caption{Steady NACA 0012 flow, $\mathrm{Re}_c=1000$, with OW in the wall closure. (a) Speed and streamlines. (b) Vorticity with clipping at $\pm50$. (c) Leading edge, every fourth coordinate line in $\xi$ and every second in $s$. (d) Upper-surface skin friction $C_f=-2\omega_w/\mathrm{Re}_c$. The $347\times51$ upper-half solution is reflected about the chord.}\label{fig:airfoil}
\end{figure}

\subsubsection{Leading error of the wall derivative}
A zero-energy variation must be a single cubic across all six intervals. Its primitive, taken from the wall, vanishes at all seven endpoints by the zero-mean constraints. Since the primitive has degree at most four, the variation is zero. This establishes uniqueness and, by applying the argument to a continuous cubic with the prescribed wall value, exact reproduction through degree three.

Define $z_k=s_k/d$. For $v\in C^5$ with $v(0)=0$, integrate its Taylor expansion over each interval and apply Eq.~\eqref{eq:wallrow}. The first three moments reproduce the derivative, leaving
\begin{equation}\label{eq:wallmoment}
\begin{aligned}
 D_\tau v-v'(0)&=C_\tau d^3v^{(4)}(0)+O(d^4),\\
 C_\tau&=\frac{1}{120}\sum_{k=1}^6\alpha_k^\tau
 \frac{z_k^5-z_{k-1}^5}{z_k-z_{k-1}} .
\end{aligned}
\end{equation}
Solving the constrained system in exact rational arithmetic gives
\begin{equation}
 (C_{\rm HW},C_{\rm PW},C_{\rm OW})\simeq
 (0.375810,-0.212057,0.114427).
\end{equation}
OW reduces the magnitude of the leading coefficient by 69.55\% relative to HW and 46.04\% relative to PW. These coefficient ratios apply to a smooth, prescribed profile. If the layer means change by $\delta\bar v$, a second term $d^{-1}(\boldsymbol\alpha^\tau)^T\delta\bar v$ enters the derivative. This distinction motivates the two tests below.

\subsubsection{Wall vorticity at fixed flow conditions}
We compute one reference solution on a $539\times257$ grid with a fourth-order wall difference independent of the three weight vectors. For the upper surface $\Gamma$ with arc length $\ell$, define
\begin{equation}
 E_w=\frac{\int_\Gamma|\omega_w-\omega_w^{\rm ref}|\,\dd\ell}
 {\int_\Gamma|\omega_w^{\rm ref}|\,\dd\ell}.
\end{equation}

For the fixed reference profile, denoted by the superscript $\mathrm{fix}$, all three operators receive identical means from the interpolated $\psi^{\rm ref}$. The only change is the vector $\boldsymbol\alpha^\tau$. Table~\ref{tab:air} shows smaller errors for OW at all five spacings. At $h_s=0.08$, OW reduces the error by 50.12\% relative to HW and by 32.12\% relative to PW. At $h_s=0.16$, the reductions reach 70.60\% and 79.02\%, respectively. These finite-spacing reductions include higher moments and need not equal the leading-coefficient ratios in Eq.~\eqref{eq:wallmoment}.

\begin{table}[htbp]\centering
\caption{Wall-vorticity reconstruction from a common NACA 0012 reference flow. Errors are $10^4 E_w^{\rm fix}$. The final columns give the reduction in percent.}\label{tab:air}
\small\setlength{\tabcolsep}{5pt}
\begin{tabular}{rrrrrr}\toprule
$h_s$ & HW & PW & OW & $G_{\rm HW}$ & $G_{\rm PW}$\\\midrule
0.02 & 0.7741 & 0.6879 & 0.4714 & 39.10 & 31.47\\
0.04 & 2.0913 & 1.7745 & 1.3703 & 34.47 & 22.78\\
0.08 & 6.6481 & 4.8856 & 3.3163 & 50.12 & 32.12\\
0.16 & 27.9036 & 39.1010 & 8.2046 & 70.60 & 79.02\\
0.32 & 102.3935 & 237.7193 & 72.6316 & 29.07 & 69.45\\\bottomrule
\end{tabular}\end{table}

\begin{figure}[htbp]\centering
\includegraphics[width=.98\linewidth]{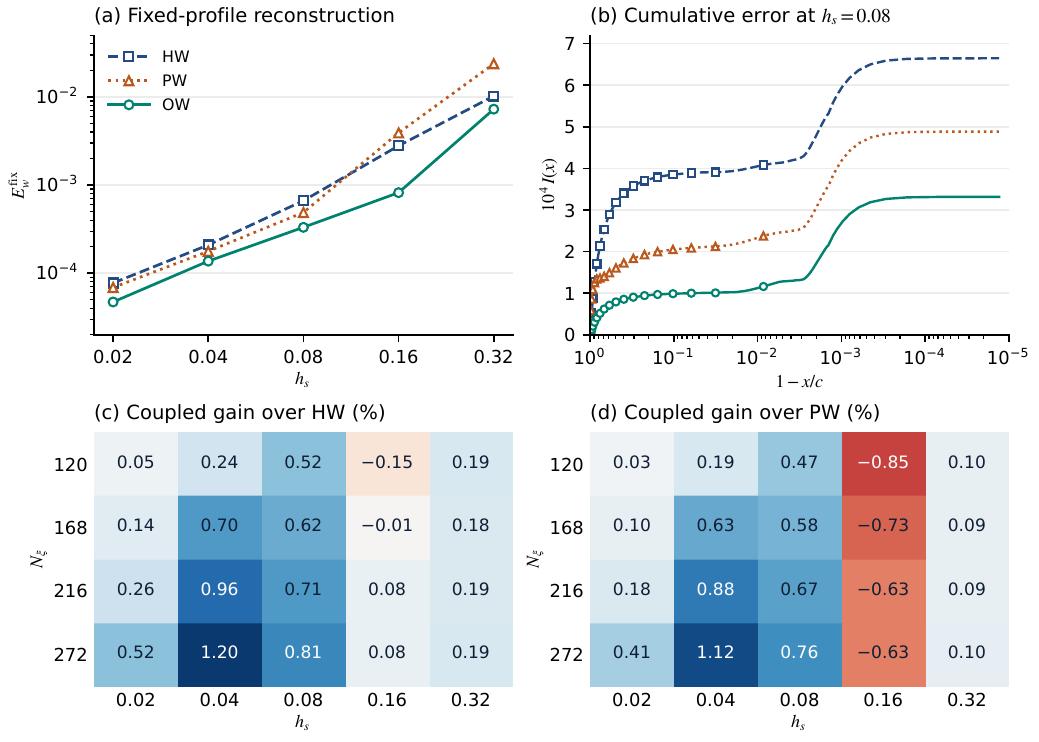}
\caption{NACA 0012 wall vorticity. (a) Reconstruction error with identical input means. (b) Cumulative relative error from the leading edge, with the trailing edge enlarged on the logarithmic abscissa. (c,d) Percentage reduction after coupling to the steady flow, with $N_\xi$ intervals on the upper surface. Positive entries denote lower error for OW.}\label{fig:wallgain}
\end{figure}

To locate the reduction, let $I(x)$ denote the numerator of $E_w^{\rm fix}$ integrated from the nose to $x$, divided by the full denominator. At $h_s=0.08$ the portion upstream of $x/c=0.95$ accounts for 87.0\% and 69.8\% of the reductions relative to HW and PW [Fig.~\ref{fig:wallgain}(b)]. The gain therefore extends over the surface upstream of the sharp trailing edge.

\subsubsection{Coupled airfoil flow}
We now include Eq.~\eqref{eq:wallrow} in both the nonlinear residual and its Jacobian. Figure~\ref{fig:airfoil} shows the resulting OW flow at $N_\xi=216$ and $h_s=0.08$. The region of high vorticity near the nose coincides with the peak of the skin-friction coefficient. We repeat the solution for all three weights, four surface resolutions and five spacings, giving 60 steady solutions.

OW reduces $E_w$ relative to both controls in 16 of 20 matched grid comparisons [Figs.~\ref{fig:wallgain}(c) and \ref{fig:wallgain}(d)]. At $N_\xi=272$ and $h_s=0.04$, the reductions are 1.20\% and 1.12\%. The sensitivity to spacing is evident at $h_s=0.16$, where the large fixed-profile gain does not persist after coupling. The wall reconstruction has a smaller leading truncation coefficient, but the change in the layer means also contributes to the coupled error. These comparisons concern wall vorticity on discrete reference grids.

\section{Conclusions}\label{sec:end}
Averaging over the initial center of a compact vortex reduces the finite-time error of the linearized viscous problem to a sum of independent wave contributions. The vortex spectrum specifies their relative importance. Joint optimization on eight triangular patches gives the single positive vector in Eq.~\eqref{ow}. Its use requires only a change of the coefficients multiplying the squared jumps. The reconstruction remains positive definite. The weights are fixed for every face and time step. Interval enclosures and exact inequality checks certify a strict local minimum and bound the loss difference for the reported decimal coefficients by $10^{-15}$.

With these weights fixed, all 32 periodic triangulations at $H=24$ admit a common comparison over release positions. For the complete linearized vortex the momentum error is below 72.5\% of the HW error and 69.5\% of the PW error for either time propagator. For freely chosen amplitudes, interference is controlled on 116 signed modes in complete shells. The restrictions on the incident spectrum in the latter statement matter. A pure wave outside the larger 146-mode support can reverse a comparison. Separately, the three nonperiodic patches of Appendix~\ref{app:space} show lower excess error in recovering spatial coefficients from means.

The same coefficients reduce different components of the transport error. The dominant gain is in phase with the exact wave on parallel grids and in quadrature on checkerboards. The larger gain predicted for parallel grids persists in the nonlinear calculation. Changing the vortex radius, translation direction, and point distribution preserves the improvement in both momentum and kinetic energy fields.

In the 114 compact-vortex pairs the median reductions relative to HW and PW are 48.22\% and 54.56\% for momentum, and 51.75\% and 57.24\% for the area mean of absolute kinetic energy error. The integrated kinetic energy bias improves against both controls in 107 cases. These results support the use of one set of weights for smooth, periodic viscous vortex transport at the tested viscosity and observation time. Extension to inviscid flow requires a separate stability treatment.

The same trend survives an eight-direction sweep at fixed speed and a separate Taylor--Green calculation with zero mean translation. In 21 matched pairs, the reductions on parallel diagonals exceed those on checkerboards by median differences of 39.78 and 41.51 percentage points relative to HW and PW. This dependence on connectivity links the nonlinear results to the decomposition of the transverse wave error.

For the NACA 0012 airfoil, the same derivative penalties reduce the magnitude of the leading wall-derivative error coefficient by 69.55\% and 46.04\% relative to HW and PW. Reconstructing a common flow confirms a reduction at each of the five tested spacings. After coupling, the gains in wall vorticity are more modest. The strongest evidence for these weights remains the transport of smooth viscous vortices on irregular triangular meshes.

\section*{Acknowledgments}
This independent research received no specific funding.
\section*{Author declarations}
\subsection*{Conflict of interest}
The author has no conflicts to disclose.
\subsection*{Author contributions}
\textbf{Chong-Bo Zhou:} Conceptualization, methodology, and writing---review and editing.
\section*{Data availability}
The numerical data and computer programs supporting this study are available from the corresponding author upon reasonable request.

\appendix
\section{Certification of the constrained minimum}\label{app}
The proof uses exact rational geometry and outward-rounded real and complex balls in Arb.\cite{arb} The two free coordinates of the verification center are $c_1=0.21037894671872415$ and $c_2=0.019323747271125527$. For the comparison in Eq.~\eqref{gap} we evaluate the full decimals $\tau_1=0.21037895530424924$ and $\tau_2=0.019323746270713274$, with $\tau_3=h_3/16$ exactly. The flow solver uses the nearest binary64 representations. We distinguish the rational calculation from rounding in the flow solver.

\subsection{Analytic continuation and remainder bounds}
For $H=24$, grouping the 196 signed waves by their patch phases modulo 12 and pairing opposite phases leaves 72 classes per patch. Columns belonging to one class are propagated together and their squared errors are added separately. All $8\times72$ classes are enclosed. Adjoin the eight mean equations to the 72 reconstruction equations. For one phase let $G$ be this augmented matrix at the center, $B_0$ its mean injection, $G_j$ the coefficient of $x_j$, $X=G^{-1}B_0$, and $D_j=G^{-1}G_j$. Then
\begin{equation}
 X(x)=(I+\textstyle\sum_{j=1}^3 x_jD_j)^{-1}X,\qquad L(x)=\mathcal A X(x),
\end{equation}
where $\mathcal A$ denotes the linear assembly of the generator. Use the maximum absolute row sum norm. For $R_0=2^{-10}$ and $\rho_D=\sum_j\|D_j\|_\infty$, every class satisfies $\rho_D R_0<0.032$. The Neumann series is analytic for $|x_j|\le R_0$. Let $a_1,a_2$ sum the norms of its assembled first- and second-degree coefficients, respectively, and let $v=\sum_j\|D_j X\|_\infty$. With an induced bound $f_0$ for $\mathcal A$,
\begin{equation}
\|L(x)-L(0)\|_\infty\le
a_1R_0+a_2R_0^2+f_0vR_0\frac{(\rho_D R_0)^2}{1-\rho_D R_0}=\delta .
\end{equation}
The implementation uses four times the row norm of the flux array for $f_0$ because four component rows are combined. The same majorant bounds the truncated series. For $0\le s\le1$, decompose $128s=8a+b+\eta$ with $0\le a\le16$, $0\le b<8$ integers and $0\le\eta<1$. The product of the maximum norms of $e^{8aL(0)/128}$ and $e^{bL(0)/128}$ times $e^{\|L(0)\|_\infty/128}$ bounds the unperturbed propagator by $M_0$. Variation of constants and Gronwall's inequality then give $M_0 e^{M_0\delta}$ for the perturbed propagator.

For complex arguments, replace the squared modulus of an error component $d(x)$ by $\overline{d(\bar x)}d(x)$. This holomorphic continuation agrees with the loss on real arguments. Each unit incident cell mean has magnitude at most one and $\operatorname{tr}W=4$. For each wave use $4(1+M_0e^{M_0\delta})^2$ times its spectral mass, then normalize and average as in Eq.~\eqref{loss}. This yields a common bound $B<3.26\times10^{10}$ for the loss and the corresponding truncated-generator constructions.

\subsection{Derivative bounds and formal verification}
A bivariate Taylor coefficient of total degree $j$ is bounded by $B/R_0^j$. At relative radius $s<1$ the remainder after degree $d$ is bounded by
\begin{equation}
\mathcal R_d(s,B)=Bs^{d+1}\left(\frac{d+2}{1-s}+\frac{s}{(1-s)^2}\right).
\end{equation}
On the active face use $d=5$ and radius $r_f=2^{-31}$. For the first normal derivative use $d=2$, radius $r=2^{-32}$ and bound $B/R_0$. Truncating the generator at degree five on the face and degree three off it preserves all the required Taylor coefficients of the exponential. A centered normal difference with step $h_n=2^{-61}$ adds at most $(B/R_0)(h_n/R_0)^2/[1-(h_n/R_0)^2]$ by the one-variable Cauchy bound.

Scale each square to unit radius. Sample at $(\cos(i\pi/d),\cos(j\pi/(d+1)))$ for $0\le i\le d$, $0\le j\le d+1$ and even $i+j$. Enlarge the samples by the remainder bounds before inverting the monomial evaluation matrix with interval arithmetic. This encloses the Taylor coefficients, including the uncertainty due to truncation. For each Hessian entry sum the differentiated terms of degrees three to five in absolute value. With $s=r_f/R_0$, the remaining tail is at most $Bs^6 7^3/[r_f^2(1-8s)]$, since $(j+1)j^2\le(j+1)^3$. The normal derivative is bounded from below by subtracting the nonconstant terms and the tail from its constant coefficient.

At 160-bit precision for wave matrices and 320 bits for the coefficient solves, with intermediate interval endpoints rounded outwards to multiples of $2^{-260}$, we obtain $H_{11}>0.01201$, $H_{22}>0.22340$, $|H_{12}|<0.01416$ for the tangential Hessian. These bounds make $H-0.01I$ positive definite. The gradient norm is below $3.50\times10^{-13}$ and the normal derivative exceeds 0.0501. The deployed and central losses are enclosed respectively by $0.269693283876106832$ and $0.269693283876106552$, each with radius $10^{-18}$.

Lean~4.24.0 verifies the coefficient comparisons, the Gram and scalar inequalities, the disk argument under its stated hypotheses, and the integer certificate for Eq.~\eqref{boxbounds} and Eq.~\eqref{gap}.\cite{lean} The interval enclosures are external inputs to Lean. The analytic continuation, compactness, geometric kernel argument, and connection of the matrix assembly to the differential equations are supplied by the mathematical derivation. Separate exact checks verify the pair counts from the recorded decimal errors.

The eight Lean files for the original optimization and flow comparisons include the residual inequality from the two normal equations and the homogeneous polynomial comparison in Eq.~\eqref{damping}. Rational checks identify the extremal coefficients. The nonnegative weighted average in the proof extends the bounds to real phases. The count checks cover the 114 compact-vortex and 48 independent benchmark comparisons. The new angular and airfoil results are numerical checks.

\section{Error bounds without averaging over the center}\label{app:coherence}

\subsection{Wave amplitudes and time propagation}

We store both signs of each incident wave. For the full state $P=I$, while for momentum $P$ adds $\bv(q_1-\sqrt{\gamma-1}\,q_4)/c$ to the two velocity components in each cell. The input to a stored column includes the Fourier coefficient of the unit vortex. It is nonzero throughout the disk $0<k\le8$, as checked by interval evaluation of the Bessel function. Removing this factor amounts to the same invertible diagonal congruence on both Gram matrices in Eq.~\eqref{coherent}.

For $H=24$ the disk meets 72 translation classes up to conjugation. There are $32\cdot72\cdot2^3=18\,432$ comparisons before restricting the columns. The three binary choices are time propagation, output, and control. Area fractions are enclosed on a grid of spacing $2^{-160}$. Real and imaginary parts of the incident responses, stored separately from the area weights, are rounded outwards from 192-bit ball arithmetic to multiples of $2^{-60}$. Integer tests of the minors in Proposition~3 give 8704 positive blocks on the complete shells and 12\,032 on the larger support. Decreasing either quoted factor by $10^{-6}$ gives a matrix that is not positive semidefinite. For the shell bound the limiting pair is $(-7,-3),(5,-3)$ on displaced pattern 9, with momentum output and exponential propagation against PW. Hence interference can determine the constant even when each pure wave has a smaller error ratio.

A separate bound controls transient growth at these parameters. Let $A=W^{1/2}LW^{-1/2}$ and at zero phase subtract the orthogonal projector onto the four weighted constant states. Conservation and exact reproduction of constants leave the mean-free evolution unchanged. With $R_4$ the fourth-degree Taylor polynomial of the exponential, put $D=R_4(A/144)$. For each pattern, vertex set, weight vector and phase, a single Hermitian matrix $Q$ satisfies
\begin{equation}\label{metric}
\begin{aligned}
 0.999 I&\prec Q\prec4.410 I,\\
 A^*Q+QA&\prec-Q/250,\qquad
 D^*QD\prec(71999/72000)^2 Q .
\end{aligned}
\end{equation}
The 74 phases up to conjugation now include all frequencies. We tested $32\cdot3\cdot74=7104$ rational matrices. For each required positive difference $M$, an approximate inverse Cholesky factor $C$ is accepted only if an interval bound gives $\|I-C^*MC\|_2<1$ using a dominating matrix norm. The norm of a mean-free solution in the area metric is consequently bounded by its initial norm times $\sqrt{4.410/0.999}$ and either $e^{-t/500}$ or $(71999/72000)^n$ after $n$ steps. Different phases may require different $Q$. This result allows short-time growth and uses the stated viscosity and time step.

\subsection{Continuous translation of the complete profile}

Normalize $A=1$ in Eq.~\eqref{profile}. The incident coefficient has magnitude
\begin{equation}
 b_k=\frac{R^2 2^8 8!}{2\pi}\frac{|J_{10}(Rk)|}{(Rk)^9}.
\end{equation}
 Integration in polar coordinates gives the area-mean initial energy $R^2/(4\pi\cdot17\cdot18)$. Subtracting the energies of the 3208 signed waves with $0<k\le32$ gives a root-mean-square remainder below $3.901\times10^{-11}$. Cell averaging is contractive, $\|P\|_2\le5/4$ for momentum, and the area-scaled Frobenius norm of either numerical propagator at $T=1$ is below ten in every phase. The omitted momentum error in the area-mean norm is therefore bounded by
\begin{equation}
 (10\cdot5/4+e^{-1025\mu})\,3.901\times10^{-11}.
\end{equation}

Let $e_i(\boldsymbol s)$ be the retained error vector in cell $i$ and let $\|\cdot\|_{p,w}$ denote the area-weighted $\ell^p$ norm of the cellwise Euclidean lengths, with weights summing to one. For a square of side $\Delta=2\pi/288$ in translation space, bilinear interpolation $I_\Delta$ obeys
\begin{equation}
 \|e-I_\Delta e\|_{1,w}\le
 \frac{\Delta^2}{8}\sum_{j=1}^2\sup_{\boldsymbol s}
             \|\partial_{s_j}^2 e(\boldsymbol s)\|_{2,w}.
\end{equation}
Indeed the two one-dimensional interpolants are contractions in the supremum norm, and $\|\cdot\|_{1,w}\le\|\cdot\|_{2,w}$. For each second derivative, multiply the column bounds by $k_j^2$, sum within each translation class and combine the class bounds in quadrature.

Translations by a patch only permute cells. There remain $24^2$ inequivalent squares. Within each square let $\lambda_v$ denote the four bilinear shape functions. The OW norm of the interpolant is bounded above by $\sum_v\lambda_v\|e_{\rm OW}(v)\|_{1,w}$. For a control choose one vector $\nu_i$ in each cell, directed along the sum of its four corner errors, rounded towards zero and checked to have length at most one. It stays fixed throughout the square. A lower bound for the control norm is then $\sum_v\lambda_v\sum_i w_i\nu_i\cdot e_i(v)$. Subtract the interpolation, rounding and tail allowances from the lower bound and add them to the upper bound. Each corrected denominator is positive. The ratio of the interpolants is bounded by the largest corrected corner ratio since the $\lambda_v$ are nonnegative and sum to one. Over the 128 comparisons the maxima are below 0.72496903 and 0.69484404, respectively. This proves Eq.~\eqref{centergain} by homogeneity.

The finite checks of block margins, support counts and rational upper bounds use Lean.\cite{lean} The construction of the response intervals, trigonometric enclosures, interpolation estimates and matrix witnesses is external to the Lean checks. All conclusions here concern the specified linearized system.

\section{Recovery of spatial coefficients on a finite patch}\label{app:space}

An independent test removes the vortex and time integration altogether. Let $N$ collect the means on a finite planar patch, let $P_3$ denote the matrix of $N$ on a basis of all cubics, and suppose $\operatorname{rank}P_3=10$. Let $C u$ collect the nine nonconstant coefficients in each cell of its local $L^2$ projection. Their Gram matrix $G$ represents the broken $L^2$ norm. The map $Y_\tau$ in Eq.~\eqref{normal} reproduces $C$ on cubics. Measure smoothness on the whole plane by
\begin{equation}
 |u|_4^2=\sum_{|\alpha|=4}\binom{4}{\alpha}
 \int_{\mathbb R^2}|\partial^\alpha u|^2\,\dd\bx .
\end{equation}
The null space consists of the cubics. On the unit seminorm ball consider the sum, over the rows of $G^{1/2}(Y_\tau N-C)$, of the squared worst errors of the individual rows. Each row annihilates cubics. The supremum is taken separately for each output.

For given means let $S$ return the minimum-seminorm interpolant.\cite{duchon} Full rank fixes its polynomial part. In the quotient by cubics the orthogonal complement of the image of $\ker N$ is spanned by the columns of $\Psi Z$, where the columns of $Z$ form a basis of $\ker P_3^T$ and
\begin{equation}
 \Psi_i(\bx)=\frac{1}{|\Omega_i|}\int_{\Omega_i}
 \frac{|\bx-\boldsymbol y|^6\log|\bx-\boldsymbol y|}{4608\pi}\,\dd\boldsymbol y .
\end{equation}
Indeed, the kernel is a fundamental solution of $\Delta^4$ in two dimensions. Pairing $\Psi Z$ with $u$ gives $Z^TNu$ by integration by parts, with the moment conditions canceling the polynomial ambiguity. Thus $H_Z=Z^TN\Psi Z$ is the positive definite Gram matrix of the representers. The moment functionals are independent since a smooth test function may be supported in any one cell.

The orthogonal decomposition $u=SNu+(u-SNu)$ separates the unavoidable error $-C(u-SNu)$ from the part that depends on the weights. Applying Pythagoras to each row representer gives the excess above minimum recovery risk,
\begin{equation}\label{recrisk}
 {\cal R}_\tau=\operatorname{tr}(H_Z^{-1}D_\tau^T G D_\tau),
 \qquad D_\tau=(Y_\tau N-C)\Psi Z .
\end{equation}
Only $n-10$ directions enter this trace on $n$ cells. It vanishes identically if $n=10$. This criterion concerns projected coefficients for smooth functions, whereas Eq.~\eqref{loss} measures the evolution of a particular incident spectrum.

\begin{table}[htbp]\centering
\caption{Excess spatial recovery risk in Eq.~\eqref{recrisk} at the fixed weights. No exterior-face data enter the three patches.}\label{tab:risk}\setlength{\tabcolsep}{8pt}\renewcommand{\arraystretch}{1.16}
\begin{tabular}{lrrr}\toprule
Patch & HW & PW & OW\\\midrule
Split & $1.80706\times 10^{-2}$ & $2.45964\times 10^{-2}$ & $9.72153\times 10^{-3}$\\
Oblique & $1.59399\times 10^{-1}$ & $1.96856\times 10^{-1}$ & $9.81140\times 10^{-2}$\\
Triangular & $4.33515\times 10^{-5}$ & $5.21672\times 10^{-5}$ & $3.47782\times 10^{-5}$\\
\bottomrule\end{tabular}
\end{table}

The first patch partitions $[0,4]^2$ into four unit-height strips with successive horizontal breakpoints $(0,1,2,3,4)$, $(0,1,2,4)$, $(0,2,4)$ and $(0,4)$, counted from below. The line $x+y=1$ cuts the bottom left square. Each shared segment is a face. The second patch applies $(x,y)\mapsto(x+2y/5,y+x/4)$ to the first. The third splits each unit square of $[0,3]\times[0,2]$ along its descending diagonal. Polynomial moments are rational, and kernel moments are enclosed by repeated application of Green's identity to powers of distance times their logarithm. On these three patches OW lowers the excess in Table~\ref{tab:risk} relative to both controls. This comparison does not assert optimality for the spatial criterion on arbitrary patches.

\section{Numerical implementation and verification}\label{app:flow}
\subsection{Reference and time-step sensitivity}
Across the 114 compact-vortex comparisons, the largest change in projected reference momentum in the norm of Eq.~\eqref{err} is $8.72\times10^{-14}$. Twice this change bounds the change in a paired error difference by the reverse triangle inequality. Case by case the bound is below $1.04\times10^{-7}$ of the smaller observed margin over the two controls. This checks sensitivity to the chosen refinement. It gives no bound on a common reference bias. Halving the time step in ten $H=24$ cases for all three methods changes $E$ by at most $0.00072\%$. We exclude these repeats from all counts. The largest absolute drift in a domain mean of any conserved component is below $3.3\times10^{-16}$.

Across the three viscous benchmarks the observed changes upon reference refinement, doubled as in Eq.~\eqref{err}, are below 2.13\% of the smaller absolute gap to the controls for each comparison. For all four benchmarks we repeated the $H=24$ Delaunay calculations with half the time step. The largest relative change in $E$ was below 0.001\%.
For the eight-direction test, the largest change in projected momentum upon reference refinement is $7.84\times10^{-14}$ or less and the largest absolute drift of a conserved mean is below $2.35\times10^{-16}$.

\subsection{Regular triangular grids}
With a rising diagonal, the lattice has two triangle types per lattice site. With $\boldsymbol\xi=2\pi(k_1,k_2)/H$ and integer site offset $\boldsymbol d$, denote the corresponding blocks of the normal equations by $A_{\boldsymbol d}$ and $B_{\boldsymbol d}$. A discrete Fourier transform\cite{fft} gives
\begin{equation}
 \widehat a(\boldsymbol\xi)=
 \left[\sum_{\boldsymbol d} A_{\boldsymbol d}e^{\ii\boldsymbol\xi\cdot\boldsymbol d}\right]^{-1}
 \left[\sum_{\boldsymbol d} B_{\boldsymbol d}e^{\ii\boldsymbol\xi\cdot\boldsymbol d}\right]
 \widehat{\bar U}(\boldsymbol\xi).
\end{equation}
The inverse is $18\times18$ for each frequency. We retain all modes, transform back and evaluate the nonlinear fluxes on physical faces. All $2H^2$ triangles evolve independently. At $H=16$ we compared this implementation against sparse factorization for the Taylor--Green and isentropic vortices with each of the three weights. Maximum differences in the right-hand side and in the terminal means after 96 steps were below $4.72\times10^{-14}$ and $5.78\times10^{-15}$, respectively.

The six two-dimensional flows use $2H$ steps to $T=1$. At $H=64$, repeating all 18 runs with $4H$ steps preserves the ordering and changes $E$ by at most 0.499\%. We integrate the analytic vortex at the terminal time with 12 points per collapsed coordinate. Using ten points instead changes the projected momentum by less than $6.6\times10^{-16}$. For the other five flows the largest changes between reference levels are $1.01\times10^{-13}$ for the compact vortices, $3.08\times10^{-11}$ for Taylor--Green and $2.93\times10^{-9}$ for double shear. We keep this series separate from the displaced meshes in the statistics.

Translation by one row preserves the acoustic initial data and commutes with reconstruction, the nonlinear fluxes and every Runge--Kutta stage. Induction therefore reduces the calculation to two triangles per column. The two triangle types retain distinct averages and both momentum components. A direct full-grid comparison at $H=16$ gives a maximum terminal discrepancy below $3.6\times10^{-15}$. At $H=512$, 1024 representative triangles describe the 524288-cell torus.
The reference solves the one-dimensional compressible viscous equations with 128 Fourier grid points and 8192 steps. Halving either number separately changes the projected momentum at $H=512$ by less than $1.2\times10^{-16}$. Repeating the finite volume runs with $12H$ steps changes the momentum by less than $6.4\times10^{-16}$ at that resolution. 

\subsection{Airfoil coordinates and surface quadrature}
The upper half plane uses symmetry on the chord extension, a uniform stream at the outer mapped boundary $s=6$ and a wake outlet at $\xi=6$. Across the trailing-edge cut we match values and first derivatives. The velocity and vorticity are given by $(\psi_y,-\psi_x)$ and $-\nabla^2\psi$. Damped Newton iteration reduces the maximum row-scaled equation residual below $2\times10^{-10}$. We interpolate wall vorticity by cubic splines and integrate on the union of surface partitions by twelve-point Gauss quadrature. The reference solution uses a separate grid and the same interior equations. This comparison checks numerical sensitivity within the steady symmetric model.

For Eq.~\eqref{eq:wallmoment}, we use coordinates centered on each interval and scaled by its width. Let $D$ collect the distance-scaled jump rows, $W_\tau$ repeat the four penalties on each interface, $B$ impose the six means and the wall value, and $g$ evaluate the first derivative in units of $d$. We solve the adjoint constrained system
\begin{equation}
 \begin{bmatrix}D^TW_\tau D&B^T\\B&0\end{bmatrix}
 \begin{bmatrix}y\\\lambda\end{bmatrix}=
 \begin{bmatrix}g\\0\end{bmatrix}.
\end{equation}
Symmetry gives $\alpha_k^\tau=\lambda_k$ for $k=1,\ldots,6$. Exact rational elimination verifies the system and the first three moment identities. The independent floating-point QR calculation agrees with the resulting coefficients within $10^{-11}$.

In the fixed-profile test a quintic spline in $s$ supplies the six streamfunction differences at each surface station. Both endpoints retain the symmetry conditions of the reference calculation. We vary the spline degree from three to five to seven, with and without a clamped wall derivative, on three source grids of dimensions $347\times169$, $436\times213$, and $539\times257$. At $h_s=0.08$ the reductions range from 50.11\% to 52.17\% against HW and from 32.02\% to 33.96\% against PW. In the coupled study the count of joint reductions is 15, 16, and 16 for the three reference grids, respectively. This check measures reference sensitivity and does not bound the error in the continuum limit.

\end{document}